\documentclass[reprint, amsmath, amssymb, aps, prl, superscriptaddress, longbibliography]{revtex4-2}

\usepackage{physics}
\usepackage{graphicx}
\usepackage{amsthm}
\usepackage{microtype}
\usepackage[colorlinks]{hyperref}
\hypersetup{linkcolor=magenta,urlcolor=blue,citecolor=blue}

\newtheorem{theorem}{Theorem}
\newtheorem{lemma}{Lemma}
\newtheorem{corollary}{Corollary}

\newcommand{\Esq}{E_{\mathrm{sq}}}
\newcommand{\Esqcl}{E_{\mathrm{sq}}^{\mathrm{cl}}}
\newcommand{\Ecemi}{E_{I}}
\newcommand{\id}{\mathrm{id}}
\newcommand{\Fswap}{\mathsf{F}_{AB}}
\newcommand{\supp}{\operatorname{supp}}
\newcommand{\Dcc}{D_{\mathrm{cc}}}
\newcommand{\Ccc}{C_{\mathrm{cc}}}
\newcommand{\av}[1]{\langle #1 \rangle_{\sigma}}
\newcommand{\Trsub}[2]{\operatorname{Tr}_{#1}\qty[#2]}

\begin{document}

\title{Separating Squashed Entanglement from Conditional Entanglement of Mutual Information}

\author{Xingze Qiu}
\email{xingze@tongji.edu.cn}
\affiliation{School of Physics Science and Engineering, Tongji University, Shanghai 200092, China}

\author{Yunguang Han}
\affiliation{College of Computer Science and Technology, Nanjing University of Aeronautics and Astronautics, Nanjing 211106, China}

\author{Jinfu Gu}
\affiliation{School of Physics Science and Engineering, Tongji University, Shanghai 200092, China}

\date{\today}

\begin{abstract}
Squashed entanglement conditions bipartite correlations on one joint quantum memory, whereas conditional entanglement of mutual information (CEMI) assigns separate memories to each party and subtracts their mutual information. Both additive measures agree on pure states, yet unrestricted memory dimensions have left open when they differ on mixed states. We prove that they coincide if and only if a finite classical record attains squashed entanglement, with a stability bound independent of both memory dimensions. For two qubits, equality holds precisely for pure or separable states; every mixed entangled pair therefore exhibits strict separation and catalytic irreversibility. In any finite dimension, separation holds whenever an entangled state misses at most one dimension from its marginal support product. On $d$-dimensional antisymmetric states, simultaneous recovery on both memories certifies relative separation growing at least as $d/\log d$. This yields distillable sequences with vanishing catalytic yield yet diverging formation cost, and fixes the exact CEMI sharing range even at arbitrarily small collective squashed entanglement. These classical and shareability methods replace separate-memory lower bounds to certify catalytic loss and entanglement sharing.
\end{abstract}

\maketitle

{\it Introduction}---Correlations between distant quantum systems blend classical randomness with entanglement~\cite{Horodecki2009}. For pure states, external systems factor out and entanglement reduces to the entanglement entropy~\cite{BBPS1996}. For mixed states, a central question is how much correlation survives given side information~\cite{BDSW1996,Horodecki2009}. Half the conditional mutual information sets the communication cost of quantum state redistribution~\cite{DevetakYard2008,Oppenheim2008}, and its minimum over one joint memory defines squashed entanglement $\Esq$~\cite{Christandl2004}. With separate memories at Alice and Bob, we subtract the mutual information of those memories from the correlation between their laboratories. Half the minimum defines conditional entanglement of mutual information (CEMI), $\Ecemi$, which governs partial state merging~\cite{Yang2008}. Both additive measures agree on pure states, decrease under local operations and classical communication (LOCC), and vanish precisely on separable states~\cite{Horodecki2009,Brandao2011,Brandao2012,Li2018}. A shared classical record defines classical squashed entanglement $\Esqcl$, which upper bounds both measures~\cite{Tucci2002,NagelRaggio2003,Yang2009}.

Classical records copy freely, whereas unknown quantum states cannot generally be broadcast~\cite{Barnum1996,Piani2008}. Still, separate memories need not be copies and may share entanglement, so no-broadcasting does not settle whether $\Esq \le \Ecemi$ is strict on mixed states~\cite{LancienWinter2017,Berta2024}. Both optimizations allow arbitrarily large memories~\cite{Beigi2014,Wolff2026}, and even partially dephased Bell pairs can lack a finite optimal extension for $\Esq$~\cite{Ahmed2026}. Ruling out a finite split cannot exclude larger approximations. Yet this gap sets sharp physical limits. Even with correlated catalysts, $\Esq$ caps distillation while $\Ecemi$ lower bounds formation~\cite{Lami2024,LipkaBartosik2024}, so any strict separation forces mixed-state irreversibility~\cite{VC2002,Vidal2002,Lami2023}. Moreover, $\Esq$ obeys additive monogamy~\cite{Koashi2004}, whereas universal sharing limits for $\Ecemi$ remain unknown~\cite{LancienWinter2017,Lancien2016,GourGuo2018}.

Here we resolve both questions across all finite dimensions. When separate memories nearly match a joint one, Bob's adds little about Alice's system beyond hers. Measuring her memory then extracts a classical record with error independent of memory size. Thus $\Ecemi = \Esq$ precisely when finite classical conditioning attains $\Esq$, so any joint extension below $\Esqcl$ certifies separation without optimizing separate memories. Next, each component of an optimal classical decomposition fills all available support directions. A weakly coupled qubit can then record shared fluctuations and lower the residual correlation. This proves generic higher-dimensional separation, classifies all two-qubit states, and forces catalytic irreversibility on every mixed entangled pair. At large dimension $d$, iterated simultaneous recovery on both memories creates many partners of Alice's system in one state. On antisymmetric states, limited shareability forces $\Ecemi/\Esq = \Omega(d/\log d)$ and produces distillable sequences with vanishing catalytic yield yet diverging cost. This bound also fixes the exact CEMI sharing range, even at arbitrarily small collective $\Esq$. These methods directly probe catalytic limits and entanglement sharing in quantum networks.

\begin{figure*}[t]
\centering
\includegraphics[width=0.85\textwidth]{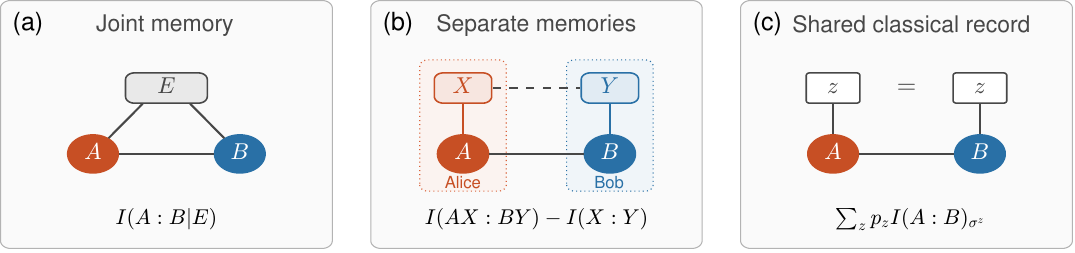}
\caption{Three ways to condition correlations of $\rho_{AB}$, showing twice each cost before minimization. (a) A joint quantum memory $E$ holds side information for $A$ and $B$, leaving $I(A:B|E)$. (b) Alice and Bob hold separate memories $X, Y$ in laboratories $AX, BY$ (dotted boxes). Since $X, Y$ may be correlated or entangled (dashed line), subtracting $I(X:Y)$ from $I(AX:BY)$ removes memory correlations. (c) A classical label $z$ with probability $p_z$ copies identically to both sides, leaving the average mutual information of conditional states $\sigma^z$. The diagrams group registers without assuming independence.}
\label{fig:conditioning}
\end{figure*}

{\it Classicality criterion}---Consider a state $\rho_{AB}$ on a finite-dimensional Hilbert space $\mathcal{H}_A \otimes \mathcal{H}_B$ shared by Alice ($A$) and Bob ($B$). Side information is held in auxiliary registers of arbitrary finite size. A joint memory $E$ corresponds to a tripartite extension $\omega_{ABE}$ obeying $\Tr_E \omega_{ABE} = \rho_{AB}$, whereas separate memories $X$ at Alice and $Y$ at Bob correspond to a four-party extension $\omega_{ABXY}$ obeying $\Tr_{XY} \omega_{ABXY} = \rho_{AB}$. For classical side information, a shared label $z$ with probability $p_z$ prepares conditional states $\sigma^z$ forming a finite convex decomposition $\rho_{AB} = \sum_z p_z \sigma^z$. For any state $\omega$ and subsystem $U$ with complement $\bar{U}$, let $\omega_U = \Tr_{\bar{U}} \omega$ be its reduced state ($\omega_U = \omega$ for the full system). Its von Neumann entropy in bits ($\log = \log_2$) is $S(U)_\omega = -\Tr(\omega_U \log\omega_U)$, which defines the conditional entropy $S(U|V)_\omega = S(UV)_\omega - S(V)_\omega$. Mutual information $I(U:V) = S(U) + S(V) - S(UV)$ measures total correlations, while conditional mutual information $I(U:V|R) = S(U|R) - S(U|VR)$ measures those left given $R$. We omit state subscripts when clear.

Figure~\ref{fig:conditioning} illustrates these three conditioning architectures. They define the joint, separate, and classical entanglement measures~\cite{Christandl2004,Yang2008,Tucci2002,NagelRaggio2003,Yang2009}
\begin{align}
\Esq(\rho) &= \tfrac{1}{2}\inf_{\omega_{ABE}} I(A:B|E)_\omega, \label{eq:esq} \\
\Ecemi(\rho) &= \tfrac{1}{2}\inf_{\omega_{ABXY}} [I(AX:BY)_\omega - I(X:Y)_\omega], \label{eq:cemi} \\
\Esqcl(\rho) &= \tfrac{1}{2}\min_{\sum_z p_z \sigma^{z} = \rho} \sum_z p_z I(A:B)_{\sigma^{z}}. \label{eq:classical}
\end{align}
Equations~\eqref{eq:esq} and \eqref{eq:cemi} optimize over all finite-dimensional extensions of $\rho_{AB}$. Equation~\eqref{eq:classical} allows mixed $\sigma^z$ and attains its minimum with at most $(\rank\rho)^2$ terms [Supplemental Material (SM), Sec.~I~\cite{OurSM}]. Any pure state $\psi = \ketbra{\psi}{\psi}$ on $AB$ obeys $S(AB)_\psi = 0$ and $S(A)_\psi = S(B)_\psi$, while every extension factorizes from $AB$, so all three measures equal the entanglement entropy $S(A)_\psi$. Restricting Eq.~\eqref{eq:classical} to pure decompositions $\rho = \sum_z p_z \psi^z$ yields the entanglement of formation $E_F(\rho) = \min \sum_z p_z S(A)_{\psi^z}$~\cite{BDSW1996}.

To compare separate and joint conditioning on the same split extension $\omega_{ABXY}$, we view $E = XY$ as one joint memory and denote the unoptimized costs by $s_\omega = I(A:B|XY)_\omega/2$ and $c_\omega = [I(AX:BY)_\omega - I(X:Y)_\omega]/2$. In conditional entropies, $2c_\omega = S(A|X) + S(B|Y) - S(AB|XY)$ and $2s_\omega = S(A|XY) + S(B|XY) - S(AB|XY)$. Subtracting the two cancels $-S(AB|XY)$ and gives~\cite{Wilde2015,WildeSep}
\begin{equation}
2(c_\omega - s_\omega) = \delta_X + \delta_Y,
\label{eq:excess}
\end{equation}
where $\delta_X = I(A:Y|X)_\omega$ measures what $Y$ adds about $A$ beyond $X$, and $\delta_Y = I(B:X|Y)_\omega$ exchanges the parties. Both terms are nonnegative by strong subadditivity~\cite{Lieb1973}, and both vanish when identical classical labels are stored in orthogonal states of $X$ and $Y$ (SM Sec.~I~\cite{OurSM}). This yields the hierarchy
\begin{equation}
\Esq \le \Ecemi \le \Esqcl \le E_F.
\label{eq:hierarchy}
\end{equation}
Define the gaps $\gamma(\rho) = \Ecemi(\rho) - \Esq(\rho)$ and $G(\rho) = \Esqcl(\rho) - \Esq(\rho)$. By Eq.~\eqref{eq:excess}, $\gamma(\rho) = \inf_{\omega_{ABXY}}[s_\omega - \Esq(\rho) + (\delta_X + \delta_Y)/2]$ sums three nonnegative terms. Trivial memories make $\delta_X = \delta_Y = 0$ without approaching $\Esq$, so $\gamma = 0$ requires one sequence of extensions driving $s_\omega \to \Esq$, $\delta_X \to 0$, and $\delta_Y \to 0$ simultaneously. Theorem~\ref{thm:main} identifies precisely when such a sequence exists.

\begin{theorem}[Classicality criterion]
\label{thm:main}
For every finite-dimensional bipartite state $\rho_{AB}$,
\begin{equation}
\Ecemi(\rho) = \Esq(\rho) \iff \Esqcl(\rho) = \Esq(\rho).
\label{eq:main_equiv}
\end{equation}
With $d = \min\{\dim A, \dim B\}$, there exists a continuous nondecreasing modulus $\varepsilon_d$ obeying $\varepsilon_d(0) = 0$ and $\varepsilon_d(t) = O_d\qty(t^{1/4}\log(1/t))$ as $t \downarrow 0$ such that
\begin{equation}
0 \le \gamma(\rho) \le G(\rho) \le \gamma(\rho) + \varepsilon_d\qty(\gamma(\rho)).
\label{eq:universal_bound}
\end{equation}
\end{theorem}

Because the prefactor in $O_d(\cdot)$ never depends on memory dimensions, any strict gap $G > 0$ certifies $\gamma > 0$ without lower bounding $\Ecemi$. By additivity, regularized $\Esqcl$ and asymptotic replica mutual information agree with $\Esq$ on the same states~\cite{Piani2009,Mazzola2026}. Measuring memories one by one also extends Eq.~\eqref{eq:universal_bound} to multipartite total correlation (Appendix~A and SM Sec.~I~\cite{OurSM}).

To prove Theorem~\ref{thm:main}, we extract a classical record by measuring only $X$ (explicit moduli in Appendix~A and full proof in SM Sec.~I~\cite{OurSM}). By symmetry, set $\dim A = d$; the case $d = 1$ is immediate because $\rho_{AB}$ is product. Let $J(A:U)$ be the largest mutual information $I(A:Z)$ between untouched $A$ and the outcome $Z$ of a measurement on $U$~\cite{Henderson2001,Ollivier2001}. When $\delta_X$ is small, approximate Markov recovery supplies a channel $\mathcal{R}$ on $X$ with root fidelity $F\bigl(\omega_{AXY}, (\id_A \otimes \mathcal{R})\omega_{AX}\bigr) \ge 2^{-\delta_X/2}$, where $F(\xi,\zeta) = \norm{\sqrt{\xi}\sqrt{\zeta}}_1$ and $\norm{H}_1 = \Tr\sqrt{H^\dagger H}$~\cite{Hayden2004,Fawzi2015,Junge2018}. Any measurement on $XY$ can thus be simulated on $X$ alone, and angular continuity of quantum-classical conditional entropy~\cite{Liu2023} bounds $J(A:XY) - J(A:X) = O_d(\sqrt{\delta_X})$ independently of memory dimensions.

We now apply an optimal finite measurement $X \to Z$ attaining $J(A:X)$ (SM Sec.~I~\cite{OurSM}), leaving $Y$ untouched in a post-measurement state $\theta_{ABYZ}$. Each outcome $z$ occurs with probability $p_z$ and prepares $\sigma^z$ on $AB$. Any adaptive measurement of $Y$ chosen from $Z$ acts jointly on $XY$, so its conditional gain cannot exceed $J(A:XY) - J(A:X)$. Conversely, any trace-distance correlation on $AY$ is detected by a binary measurement on $Y$ (Appendix~A). Pinsker's inequality and entropy continuity~\cite{Winter2016} therefore bound $I(A:Y|Z)_\theta \le \eta_d(\delta_X) = O_d\qty(\delta_X^{1/4}\log(1/\delta_X))$, where the $1/4$ exponent reflects two successive square roots.

Finally, we discard $Y$ to leave a classical extension $Z$ with cost $I(A:B|Z)_\theta = \sum_z p_z I(A:B)_{\sigma^z} \ge 2\Esqcl(\rho)$. Operations on a conditioning register can raise conditional mutual information, so we first move $Z$ out of the conditioning slot via the chain rule $I(A:B|YZ)_\theta \le I(AZ:B|Y)_\theta$. Data processing on $AX \to AZ$ at fixed $Y$~\cite{Lindblad1975} and Eq.~\eqref{eq:excess} then give $I(AZ:B|Y)_\theta \le I(AX:B|Y)_\omega = \delta_Y + 2s_\omega = 2c_\omega - \delta_X$. Strong subadditivity and the chain rule yield
\begin{align}
2\Esqcl(\rho) &\le I(A:B|Z)_\theta \le I(A:Y|Z)_\theta + I(A:B|YZ)_\theta \nonumber \\
&\le \eta_d(\delta_X) + 2c_\omega - \delta_X.
\label{eq:local_record}
\end{align}
We drop $-\delta_X/2 \le 0$ and note from Eq.~\eqref{eq:excess} that $\delta_X \le 2(c_\omega - s_\omega) \le 2(c_\omega - \Esq)$. Since $\eta_d$ is nondecreasing, taking any sequence with $c_\omega \to \Ecemi(\rho)$ proves Eq.~\eqref{eq:universal_bound} with $\varepsilon_d(t) = \eta_d(2t)/2$ without assuming attainment, and Eq.~\eqref{eq:hierarchy} gives Eq.~\eqref{eq:main_equiv}.

{\it Support separation}---Theorem~\ref{thm:main} shifts the task of proving $\Esq < \Ecemi$ to finding a joint extension that beats $\Esqcl(\rho)$. For $\rho_{AB}$ with marginals $\rho_A$ and $\rho_B$, let $\supp\rho$ be the orthogonal complement of its kernel and $\Delta(\rho) = \rank\rho_A\,\rank\rho_B - \rank\rho$ its support corank relative to $\supp\rho_A \otimes \supp\rho_B$. Theorem~\ref{thm:support} classifies all two-qubit states and proves generic separation in higher dimensions.

\begin{theorem}[Support separation and two-qubit classification]
\label{thm:support}
For every two-qubit state $\rho$,
\begin{equation}
\Ecemi(\rho) = \Esq(\rho) \iff \rho \text{ is pure or separable}.
\label{eq:qubits}
\end{equation}
Every mixed entangled two-qubit state, and every entangled state in arbitrary finite dimensions with $\Delta(\rho) \le 1$, satisfies
\begin{equation}
\Esq(\rho) < \Ecemi(\rho) \le \Esqcl(\rho) < E_F(\rho),
\label{eq:strict}
\end{equation}
with strict separation at both ends.
\end{theorem}

Put $m(\sigma) = I(A:B)_\sigma/2$. Showing $\Esq(\rho) < m(\rho)$ alone does not suffice because classical mixing can already beat $m(\rho)$. Take instead a finite ensemble $\rho = \sum_j p_j \sigma^j$ attaining Eq.~\eqref{eq:classical}. Any entangled $\rho$ contains a positive-weight entangled component $\sigma$. If some extension of $\sigma$ yields $I(A:B|E) < 2m(\sigma)$, attaching it alongside the label $j$ only on branch $\sigma$ gives $\Esq(\rho) < \Esqcl(\rho)$, and Theorem~\ref{thm:main} enforces $\Esq(\rho) < \Ecemi(\rho)$. Two principles guarantee such an extension (Appendix~B and SM Sec.~II~\cite{OurSM}).

First, optimality forces every positive-weight component $\sigma$ to fill all available directions inside $\supp\rho$,
\begin{equation}
\supp\sigma = \supp\rho \cap (\supp\sigma_A \otimes \supp\sigma_B).
\label{eq:contact}
\end{equation}
Suppose instead that a unit vector $\ket{v}$ lies in the right-hand side orthogonal to $\supp\sigma$, and pick $\kappa > 0$ so that $\kappa\rho - \ketbra{v}{v} \ge 0$. For small $t > 0$, we rescale all ensemble weights by $1 - \kappa t$, add $t\ketbra{v}{v}$ to branch $\sigma$, and append $t(\kappa\rho - \ketbra{v}{v})$ so the average state remains $\rho$ (Appendix~B). Because $\ket{v} \in \supp\sigma_A \otimes \supp\sigma_B$, neither reduced state gains a new eigenvalue and local entropies vary by $O(t)$. By contrast, the new order-$t$ joint eigenvalue raises the weighted joint entropy by $t\log(1/t) + O(t)$, which lowers the average cost and contradicts optimality. Counting dimensions then gives $\Delta(\sigma) \le \Delta(\rho)$. Every pure entangled state of Schmidt rank $s \ge 2$ has $\Delta = s^2 - 1 \ge 3$, so any entangled state with $\Delta(\rho) \le 2$ obeys $\Esqcl(\rho) < E_F(\rho)$. This threshold is sharp at $\Delta(\rho) = 3$ on $\mathbb{C}^2 \otimes \mathbb{C}^3$ (Appendix~B).

Second, we weakly couple a memory qubit $E$ with excited-state population of order $t$. This preserves $\sigma_{AB}$ and $I(A:B)_\sigma$ while reducing $I(A:B|E)$ by $I(A:E) + I(B:E) - I(AB:E)$, because shared fluctuations count twice locally and once jointly. We extend Lami's full-rank perturbation~\cite{Lami2026PPT} to arbitrary rank (Appendix~B and SM Sec.~II~\cite{OurSM}). Within this weak-qubit family, a leading $-t\log(1/t)$ drop exists if and only if some centered local operators $O_A$ on $A$ and $O_B$ on $B$ ($\av{O_A \otimes I_B} = \av{I_A \otimes O_B} = 0$) obey
\begin{equation}
2\Re\av{O_A^\dagger \otimes O_B} > \norm{(I_{AB} - P)L\sqrt{\sigma}}_2^2,
\label{eq:test}
\end{equation}
where $L = O_A \otimes I_B + I_A \otimes O_B$, $I_A, I_B, I_{AB}$ are identity operators, $P$ projects orthogonally onto $\supp\sigma$, $\av{H} = \Tr(\sigma H)$, $\Re$ is the real part, and $\norm{H}_2^2 = \Tr(H^\dagger H)$. Operators $O_A, O_B$ need not be Hermitian because they encode off-diagonal coherences of the extension; failure of Eq.~\eqref{eq:test} rules out only a leading gain in this family.

In every case of Theorem~\ref{thm:support}, we can keep the leakage term zero (Appendix~B). When $\Delta(\sigma) = 0$, no outside space exists and any nonproduct state has correlated local observables. When $\Delta(\sigma) = 1$, opposite local shifts in the Schmidt bases of the unit vector $\ket{w}$ missing from $\supp\sigma_A \otimes \supp\sigma_B$ annihilate $\bra{w}$ before centering, and their centered covariances sum to $\bra{w}\sigma_A \otimes \sigma_B\ket{w} > 0$. On a two-dimensional two-qubit support with full marginal ranks, a product vector always exists; local operators that annihilate it induce the same nontrivial fluctuation from either site. Now combine both principles. For $\Delta(\rho) \le 1$, corank monotonicity places every entangled optimal component in the first two cases. For a mixed entangled two-qubit state, every entangled component has full marginal ranks, so Eq.~\eqref{eq:contact} forces $\supp\sigma = \supp\rho$ with rank two, three, or four. Every entangled component is therefore mixed and improvable, which also gives $\Esqcl < E_F$ and proves Theorem~\ref{thm:support}. Since full-rank states are dense and of full volume, separation is generic in fixed dimensions (additional rank-deficient classes appear in Appendix~B and SM Sec.~II~\cite{OurSM}).

Because $\Esq$ bounds distillation and $\Ecemi$ bounds formation, Theorem~\ref{thm:support} yields a direct operational consequence~\cite{Horodecki2009}. Let $D$ and $E_C$ be the asymptotic LOCC distillation and formation rates in Bell pairs per copy. The correlated-catalytic rates $\Dcc$ and $\Ccc$ allow an initially independent catalyst restored with exact joint marginal, while permitting catalyst-output correlations, vanishing target error, and catalyst dimensions growing with block size.

\begin{figure}[t]
\centering
\includegraphics[width=0.83\columnwidth]{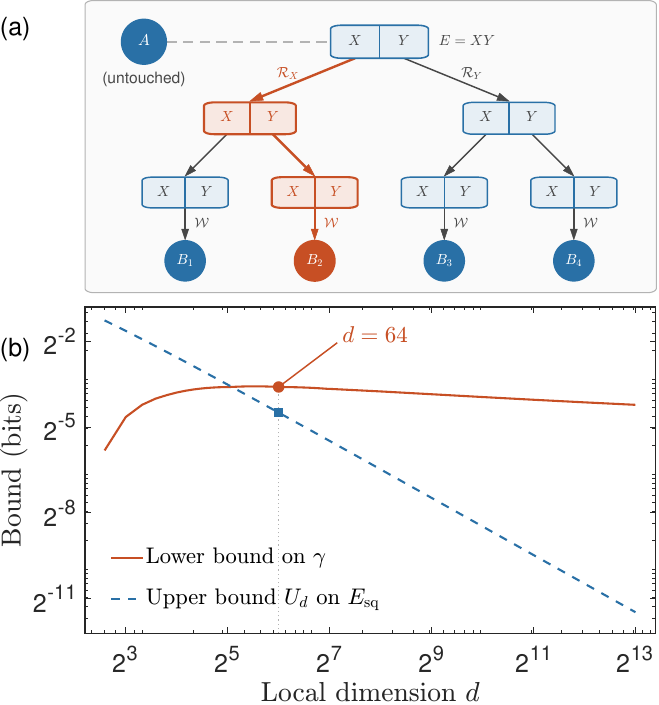}
\caption{Simultaneous recovery and separation on antisymmetric states. (a) Depth-$\ell = 2$ binary tree generating $k = 2^\ell = 4$ partners $B_1, \dots, B_4$ of untouched $A$. Internal channels $\mathcal{R}_X, \mathcal{R}_Y$ act simultaneously on disjoint $X|Y$ halves, followed by terminal recovery $\mathcal{W}$; symmetrizing partners gives a four-extendible marginal (highlighted path ends at $B_2$). (b) Lower bound on $\gamma(\alpha_d)$ from Eq.~\eqref{eq:gap_tree} (maximized over $2 \le \ell \le 32$) and $U_d$ for even $6 \le d \le 8192$ ($d = 4$ omitted as nonpositive). Crossing at $d = 34$ certifies $\Ecemi > 2\Esq$, reaching $\gamma > 0.0826$ bits and $\Ecemi/\Esq > 2.86$ at $d = 64$ ($\ell = 9$).}
\label{fig:tree}
\end{figure}

\begin{corollary}[Universal two-qubit catalytic irreversibility]
\label{cor:rates}
For every mixed entangled two-qubit state $\rho$,
\begin{equation}
0 < D = \Dcc \le \Esq < \Ecemi \le \Ccc \le E_C,
\label{eq:rates}
\end{equation}
with catalytic loss $\Ccc(\rho) - \Dcc(\rho) \ge \gamma(\rho) > 0$. Preparation and distillation of a two-qubit state are reversible, with or without correlated catalysts, precisely when the state is pure or separable.
\end{corollary}

Since $\Dcc \le \Esq$ and $\Ecemi \le \Ccc$ hold universally~\cite{Lami2024}, while every entangled two-qubit state is distillable~\cite{HHH1997} with $\Dcc = D$~\cite{Ganardi2024}, Theorem~\ref{thm:support} gives Eq.~\eqref{eq:rates}; pure states are reversible~\cite{BBPS1996} and separable states have zero rates. This links irreversibility directly to measure separation, independently of two-qubit formation formulas~\cite{Wootters1998} and recent rate-equality preprints~\cite{Ao2026,Dong2026,Ao2026Equiv,Schmitt2026,Parentin2026}. For two qubits, certifying $\gamma(\rho) > 0$ reduces to testing mixedness ($\Tr\rho^2 < 1$) and entanglement ($\det\rho^{T_B} < 0$, where $T_B$ is partial transposition on $B$)~\cite{Peres1996,HHH1996,Augusiak2008}. Both properties are accessible via few-copy or randomized measurements~\cite{Ekert2002,Bovino2005,Elben2020}. Appendix~B and SM Secs.~II and IV give a finite-sample test and certify $\gamma(\rho_q) > 1/50{,}000$ bits for dephased Bell pairs $\rho_q$ over $0.85 \le q \le 0.88$.

{\it Recovery and sharing}---To probe how far $\Ecemi$ and $\Esq$ diverge with $d = \dim A = \dim B$, consider the antisymmetric state $\alpha_d = P_- / \binom{d}{2}$ on $\mathbb{C}^d \otimes \mathbb{C}^d$, where $\Fswap$ swaps $A$ and $B$ and $P_- = (I_{AB} - \Fswap)/2$. Its classical cost is $C_d = \Esqcl(\alpha_d) = \frac{1}{2}\log[2d/(d-1)]$~\cite{Carlen2016,Bauml2015}, whereas antisymmetric multiparticle extensions give $\Esq(\alpha_d) \le U_d = O(1/d)$~\cite{Christandl2012} (Appendix~C), with equality for even $d$ shown in Ref.~\cite{Wilde2026Anti}. For $d \ge 4$, $C_d > U_d$ proves separation via Theorem~\ref{thm:main}, yet Eq.~\eqref{eq:universal_bound} weakens as $d$ grows.

We therefore keep both memories quantum. Because $\Fswap = -I_{AB}$ on the antisymmetric support, every extension $\omega_{ABXY}$ of $\alpha_d$ is swap invariant, so $\omega_{AXY} = \omega_{BXY}$ (identifying $A$ and $B$) and both excess terms in Eq.~\eqref{eq:excess} refer to $A$. Small excess means either $X$ or $Y$ alone approximately recovers $XY$ with its correlations to $A$. Since $X$ and $Y$ are disjoint, channels $\mathcal{R}_X$ and $\mathcal{R}_Y$ act simultaneously to create two pairs isomorphic to $XY$. Iterating to depth $\ell$ produces $2^\ell$ pairs, and terminal recovery $\mathcal{W}$ at each leaf yields a partner $B_j$ of untouched $A$ inside one global state [Fig.~\ref{fig:tree}(a)]. Call $\zeta_{AB}$ $k$-extendible if it is the common $AB_j$ marginal of a partner-symmetric state on $AB_1\cdots B_k$. Optimizing each path separately could assign incompatible channels at shared nodes. Instead, we average both branch amplitudes at each level and apply complex interpolation with rotated Petz maps~\cite{WildeRecovery,Junge2018,Sutter2017}, which locks one common rotation parameter across the entire tree (SM Sec.~III~\cite{OurSM}).

\begin{lemma}[Simultaneous binary-tree recovery]
\label{lem:tree}
For any state $\omega_{ABXY}$ and integer $\ell \ge 1$, there exists a $2^\ell$-extendible state $\zeta_{AB}$ satisfying
\begin{align}
-\log F(\omega_{AB}, \zeta_{AB})^2
&\le \tfrac{\ell}{2}\qty[I(A:Y|X)_\omega + I(A:X|Y)_\omega] \nonumber \\
&\quad + I(A:B|XY)_\omega.
\label{eq:tree_lemma}
\end{align}
\end{lemma}

Lemma~\ref{lem:tree} converts small separate-memory costs into close approximation by a $2^\ell$-extendible state, which directly confronts the limited shareability of antisymmetric correlations to yield Theorem~\ref{thm:asymptotic}.

\begin{theorem}[Unbounded separation and catalytic divergence]
\label{thm:asymptotic}
For every $d \ge 4$ and integer $\ell \ge 2$ with $2^\ell \ge d - 1$, putting $Q_{d,\ell} = \log[2/(1 + (d-1)2^{-\ell})]$ gives
\begin{equation}
\gamma(\alpha_d) \ge \frac{Q_{d,\ell} - 2U_d}{\ell}.
\label{eq:gap_tree}
\end{equation}
Thus $\gamma(\alpha_d) \ge (1 - o(1))/\log d$ while $\Esq(\alpha_d) = O(1/d)$, yielding $\Ecemi(\alpha_d)/\Esq(\alpha_d) = \Omega(d/\log d)$. For any integer sequence with $\log d \ll m_d \ll d$, the tensor powers $\rho_d = \alpha_d^{\otimes m_d}$ are strictly distillable at every finite $d$ yet obey, per copy of $\rho_d$,
\begin{equation}
\Dcc(\rho_d) \le \Esq(\rho_d) \to 0, \quad
\Ccc(\rho_d) \ge \Ecemi(\rho_d) \to \infty.
\label{eq:diverge}
\end{equation}
\end{theorem}

On any extension of $\alpha_d$, swap invariance simplifies the right-hand side of Eq.~\eqref{eq:tree_lemma} to $\ell c_\omega - (\ell - 2)s_\omega$ (SM Sec.~III~\cite{OurSM}). For any $k$-extendible $\zeta_{AB}$ with $k \ge d - 1$, averaging identical local unitaries across $A$ and all $k$ partners of a $k$-symmetric extension preserves $k$-extendibility and $\Tr(P_-\zeta_{AB})$ while projecting onto a Werner state. Theorem~III.7 of Ref.~\cite{Johnson2013} then bounds $\Tr(P_-\zeta_{AB}) \le [1 + (d-1)/k]/2$. Because $\alpha_d$ passes $P_-$ with certainty, measuring $\{P_-, I_{AB} - P_-\}$ and applying Lemma~\ref{lem:tree} at $k = 2^\ell$ yields $\ell c_\omega \ge Q_{d,\ell} + (\ell - 2)s_\omega$. Replacing $s_\omega$ by $\Esq(\alpha_d) \le U_d$ and taking the infimum over $c_\omega$ proves Eq.~\eqref{eq:gap_tree}. At $\ell = \lceil\log(d\log d)\rceil$, we have $Q_{d,\ell} \to 1$ and $\ell/\log d \to 1$, which proves the asymptotic lower bound. In Fig.~\ref{fig:tree}(b), the crossing at $d = 34$ implies $\gamma > \Esq$ ($\Ecemi > 2\Esq$), reaching $\gamma > 0.0826$ bits and $\Ecemi/\Esq > 2.86$ at $d = 64$ ($\ell = 9$). Local two-dimensional projections distill $\alpha_d$ at rate $D(\alpha_d) = \Theta(1/d)$ (Appendix~C). Additivity and Refs.~\cite{Lami2024,Ganardi2024} then give $\Dcc(\rho_d) = \Theta(m_d/d) \to 0$ and $\Ccc(\rho_d) = \Omega(m_d/\log d) \to \infty$, proving Eq.~\eqref{eq:diverge}.

Theorem~\ref{thm:asymptotic} also fixes the exact sharing range of CEMI across unrestricted finite dimensions. Writing $\Ecemi(A:B_i)$ and $\Esq(A:B_i)$ for the reduced state of $AB_i$ (and similarly across $A$ against $B_1\cdots B_r$), we obtain Corollary~\ref{cor:sharing}.

\begin{corollary}[Exact sharing range]
\label{cor:sharing}
Fix an integer $r \ge 2$ and arbitrary values $x_i = \Ecemi(A:B_i) \ge 0$ ($i = 1, \dots, r$), with $x_{\max} = \max_i x_i$. Over all finite local dimensions, the attainable collective values $t = \Ecemi(A:B_1\cdots B_r)$ form the exact interval
\begin{equation}
\begin{cases}
[x_{\max}, \infty), & \text{at most one } x_i > 0, \\
(x_{\max}, \infty), & \text{at least two } x_i > 0.
\end{cases}
\label{eq:range}
\end{equation}
Moreover, for any $\epsilon > 0$, every point in this interval remains attainable with $\Esq(A:B_1\cdots B_r) < \epsilon$.
\end{corollary}

Place any partner $B_i$ first. The chain rule splits twice the cost of $A$ against $B_1\cdots B_r$ into twice that of $AB_i$ (at least $2x_i$) plus one term per remaining partner $B_j$. In each extra term, we discard $X$ and view $Y$ with prior partners as one joint memory, contributing at least $2\Esq(A:B_j)$. Taking the infimum gives $t \ge x_i + \sum_{j\ne i}\Esq(A:B_j)$. Faithfulness of $\Esq$~\cite{Brandao2011,Brandao2012,Li2018} excludes $x_{\max}$ when two or more $x_i > 0$, verifying the disentangling condition~\cite{GourGuo2018}. Writing $\gamma_j = x_j - \Esq(A:B_j)$ and maximizing over $i$ yields $\sum_{i=1}^r x_i - t \le \sum_{i=1}^r \gamma_i - \max_i \gamma_i$, so any violation of additive CEMI monogamy requires strict separation on at least two pairs. Pure tripartite states obey additive CEMI monogamy, meaning every three-party violation requires a mixed state (Appendix~C).

To attain Eq.~\eqref{eq:range} with $\Esq(A:B_1\cdots B_r) < \epsilon$, we refine Ref.~\cite{Lancien2016} on the pure fully antisymmetric state of $d = r^{2N} + 1$ particles at large $N$ (Appendix~C and SM Sec.~III~\cite{OurSM}). We group $r$ disjoint blocks of $r^j$ partners ($j < N$) so that their collective CEMI exceeds one block by a factor $1 + o(1)$. Because at least $r^N$ such collections fit among the other particles, monogamy of $\Esq$ keeps block squashed entanglement below $(\log d)/r^N \to 0$. Flagged mixtures over at most $r + 1$ branches tune each pairwise CEMI to $x_i$~\cite{Yang2008}, keeping the collective value $t_0$ near $x_{\max}$ and $\Esq < \epsilon/2$. Any excess $t - t_0 > 0$ comes from a diluted antisymmetric tensor power whose second register is randomized by a unitary key split between $B_1$ and $B_2$. Corollary~\ref{cor:sharing} excludes every dimension-independent bound above $x_{\max}$, violates fixed-power monogamy for all $p > 0$, and shows that prescribed CEMI values guarantee no positive dimension-independent catalytic distillation rate.

{\it Discussion}---We have proved that separate quantum memories match a joint one precisely when a finite classical record attains squashed entanglement, with a penalty independent of memory size. Whenever quantum conditioning beats every classical record, separating the memory carries an unavoidable cost. This mechanism forces catalytic irreversibility on every mixed entangled two-qubit state, bounds additive CEMI monogamy violations by pairwise gaps, and yields unbounded relative separation with arbitrarily small collective squashed entanglement across the full CEMI sharing range.

These methods change how distributed conditioning and entanglement sharing are studied. Because our classicality criterion avoids optimizing separate memories, strict separation follows from comparing explicit joint extensions against finite classical decompositions. Paired with our arbitrary-rank perturbation test, this framework probes mixed convex roofs, tests whether separate memories ever beat optimal classical records, and extends to entangled states missing two dimensions from their marginal support product. Likewise, simultaneous recovery converts local entropic costs into compatible multipartite extensions, providing shareability tests for the three-dimensional antisymmetric state and the high-dimensional limit of CEMI. Finally, Corollary~\ref{cor:sharing} and the monogamy correction at fixed central dimension (Appendix~C) prove that quantitative sharing laws in quantum networks require physical dimension constraints.

\begin{acknowledgments}
X. Q. was supported by the Shanghai Science and Technology Project (No.~24LZ1401600).
Y. H. was supported by the National Natural Science Foundation of China (Grant Nos.~62671305 and 62201252).
\end{acknowledgments}

\nocite{Alicki2004,Arqand2023,Correa2022,Fuchs1999,FuchsCaves1995,Hoeffding1963,JainNayak2007,LiWinter2014,Streltsov2010,Takeoka2014,Uhlmann1976,Werner1989,Werner2001,Wilde2017}
\bibliography{Refs}

\clearpage

\onecolumngrid

\begin{center}
{\Large\bfseries End Matter}
\end{center}
\vspace{2pt}
\twocolumngrid

\appendix
\setcounter{secnumdepth}{0}

\renewcommand{\theequation}{A\arabic{equation}}
\setcounter{equation}{0}
\section*{Appendix A. Screening modulus and multipartite extension}

For $\dim A = d$, let $f_d(v) = 2v\log d + (1+v)\log(1+v) - v\log v$ be the Alicki-Fannes-Winter conditional-entropy continuity bound~\cite{Alicki2004,Winter2016}. Approximate Markov recovery~\cite{Fawzi2015,Junge2018} and the angular Lipschitz constant $L_d = 4\sqrt{d}/(e\ln 2)$ derived in SM Sec.~I~\cite{OurSM} yield
\begin{equation}
\begin{aligned}
J(A:XY) - J(A:X) &\le g_d(\delta_X), \\
g_d(\delta) &= \min\bigl\{f_d\bigl(\sqrt{1 - 2^{-\delta}}\bigr),\, L_d\sqrt{\delta\ln 2}\bigr\}.
\end{aligned}
\end{equation}
To bound quantum correlations on $AY$ from adaptive measurements of $Y$, write the trace distance as $T(\xi,\zeta) = \norm{\xi - \zeta}_1/2$ and put $\Xi = \xi_{AY} - \xi_A \otimes \xi_Y$ with $u = T(\xi_{AY}, \xi_A \otimes \xi_Y)$. We expand $\Xi = \sum_j [H_j/\Tr(H_j^2)] \otimes K_j$ in $d^2$ orthogonal Hermitian matrices $\{H_j\}$ on $A$ with operator norm $\norm{H_j}_\infty = 1$ and $\norm{H_j}_1 = \Tr(H_j^2)$, where $K_j = \Trsub{A}{(H_j \otimes I_Y)\Xi}$. By the triangle inequality, some $j^*$ obeys $\norm{K_{j^*}}_1 \ge 2u/d^2$. Measuring the sign of $K_{j^*}$ on $Y$ gives a binary outcome $W \in \{+,-\}$ with $T(\xi_{AW}, \xi_A \otimes \xi_W) \ge u/d^2$, so Pinsker's inequality yields $I(A:W)_\xi \ge 2u^2/(d^4\ln 2)$~\cite{Wilde2017} (sharpenable to $O(d^{-2})$ via Ref.~\cite{Correa2022}). We apply this sign measurement adaptively after an optimal finite measurement $X \to Z$ attaining $J(A:X)$; concavity of $f_d$ then bounds $I(A:Y|Z)_\theta \le \eta_d(\delta_X)$, where
\begin{equation}
\eta_d(\delta) = f_d\biggl(\min\Bigl\{1,\, d^2\sqrt{\tfrac{\ln 2}{2}\,g_d(\delta)}\Bigr\}\biggr).
\end{equation}
Both $g_d$ and $\eta_d$ are independent of $\dim X$ and $\dim Y$.

For multi-copy classical conditioning, subadditivity of $\Esqcl$ guarantees the limit $\Esq^{\mathrm{cl},\infty}(\rho) = \lim_{n\to\infty}\Esqcl(\rho^{\otimes n})/n$, while additivity of $\Esq$ and $\Ecemi$ gives
\begin{equation}
\gamma(\rho) \le \frac{1}{n}\Esqcl(\rho^{\otimes n}) - \Esq(\rho) \le G(\rho)
\end{equation}
for every $n \ge 1$. Thus $\Esq^{\mathrm{cl},\infty}(\rho)$, and hence asymptotic replica mutual information~\cite{Mazzola2026}, equals $\Esq(\rho)$ on the exact equality set of Theorem~\ref{thm:main}. For $m$-party total correlation on $A = A_1\cdots A_m$ with split memories $X = X_1\cdots X_m$ and $\delta_i = I(A_i:X_{-i}|X_i)$ (where $X_{-i}$ denotes all memories except $X_i$), we measure $X_1, \dots, X_{m-1}$ one by one and leave the largest physical system unmeasured. This yields
\begin{equation}
\gamma_m \le G_m \le \gamma_m + \frac{1}{2}\sum_{i=1}^{m-1} \eta_{\dim A_i}(2\gamma_m),
\end{equation}
where $\gamma_m = E_I^{(m)} - E_{\mathrm{sq}}^{(m)}$ and $G_m = E_{\mathrm{cl}}^{(m)} - E_{\mathrm{sq}}^{(m)}$ are the gaps among the multipartite squashed, split, and classical total-correlation measures (SM Sec.~I~\cite{OurSM}).

\renewcommand{\theequation}{B\arabic{equation}}
\setcounter{equation}{0}
\section*{Appendix B. Support constructions and two-qubit tests}

In the proof of Eq.~\eqref{eq:contact}, let $\sigma$ be a component of weight $p > 0$ and choose $\kappa > 1/\lambda_{\min}^+(\rho)$ so $\kappa\rho - \ketbra{v}{v} \ge 0$, where $\lambda_{\min}^+(\rho)$ is the smallest positive eigenvalue of $\rho$. For $0 < t < 1/\kappa$, the modified branch has weight $p_t = (1-\kappa t)p + t$ and state $\sigma_t = (1-u)\sigma + u\ketbra{v}{v}$ ($u = t/p_t$), while the appended unnormalized residual is $t(\kappa\rho - \ketbra{v}{v})$. Orthogonality $\ket{v} \perp \supp\sigma$ gives $S(\sigma_t) = (1-u)S(\sigma) + h(u)$ with binary entropy $h(v) = -v\log v - (1-v)\log(1-v)$. The average cost therefore changes by $-p_t h(u)/2 + O(t) = -(t/2)\log(1/t) + O(t) < 0$. The resulting bound $\Esqcl(\rho) < E_F(\rho)$ for $\Delta(\rho) \le 2$ is sharp at $\Delta = 3$. On $\mathbb{C}^2 \otimes \mathbb{C}^3$, the state $\rho = p\ketbra{\Phi^+}{\Phi^+} + (1-p)(I_A/2)\otimes\ketbra{2}{2}_B$ ($0 < p < 1$, $\ket{\Phi^+} = (\ket{00}+\ket{11})/\sqrt{2}$) satisfies $\Esq = \Ecemi = \Esqcl = E_F = p$.

For the weak-qubit extension on $\mathcal{S} = \supp\sigma$ with projector $P$, take traceless $M = PMP$ and $a > \norm{\sigma^{-1/2}M\sigma^{-1/2}}_\infty^2$ (with inverses taken on supports), and set
\begin{equation}
\omega(t) = \begin{pmatrix} (1-at)\sigma & \sqrt{t}\,M \\ \sqrt{t}\,M^\dagger & at\sigma \end{pmatrix}.
\end{equation}
For $U \in \{A, B, AB\}$ with complement $\bar{U}$ in $AB$, put $M_U = \Trsub{\bar{U}}{M}$ and $Q_U = \Tr(M_U^\dagger \sigma_U^{-1} M_U)$ (inverses on $\supp\sigma_U$). Block factorization and Cauchy interlacing (SM Sec.~II~\cite{OurSM}) give $I(A:B|E)_{\omega(t)} = I(A:B)_\sigma - t\log(1/t)(Q_A + Q_B - Q_{AB}) + O(t)$. Equip centered operators with the weighted norm $\norm{K}_\sigma^2 = \Tr(\sigma K^\dagger K)$, and write $M^\dagger = K\sigma$. Define $\Phi_\sigma(K) = (K_A, K_B)$ via $K_U = \Trsub{\bar{U}}{K\sigma}\sigma_U^{-1}$, with direct-sum squared norm $\norm{K_A}_{\sigma_A}^2 + \norm{K_B}_{\sigma_B}^2$. Then $Q_A + Q_B > Q_{AB}$ holds if and only if $\norm{\Phi_\sigma} > 1$. Its adjoint is $\Phi_\sigma^*(O_A, O_B) = PLP$, and expanding $\norm{PLP}_\sigma^2 > \norm{O_A}_{\sigma_A}^2 + \norm{O_B}_{\sigma_B}^2$ yields Eq.~\eqref{eq:test}.

Explicit zero-leakage pairs in Theorem~\ref{thm:support} are constructed as follows. At $\Delta(\sigma) = 1$, write the missing unit vector in its Schmidt bases as $\ket{w} = \sum_{i=1}^r s_i\ket{ii}$ ($s_i > 0$) and set $A_{ij} = s_i\ketbra{j}{i}$, $B_{ij} = -s_j\ketbra{i}{j}$ for $1 \le i,j \le r$. Then $\bra{w}(A_{ij}\otimes I_B + I_A\otimes B_{ij}) = 0$, while centering (denoted by tildes) gives $\sum_{i,j}\av{\tilde{A}_{ij}^\dagger\otimes\tilde{B}_{ij}} = \bra{w}\sigma_A\otimes\sigma_B\ket{w} > 0$. On a two-dimensional two-qubit support mapped by local unitaries to $\operatorname{span}\{\ket{00}, \ket{v}\}$ with $\ket{v} = b\ket{01} + c\ket{10} + f\ket{11}$, set $A_0 = (b\ket{0}+f\ket{1})\bra{1}$ and $B_0 = (c\ket{0}+f\ket{1})\bra{1}$. Both annihilate $\ket{00}$ and obey $(A_0\otimes I_B)\ket{v} = (I_A\otimes B_0)\ket{v} = bc\ket{00} + f\ket{v}$, which is nonscalar whenever both marginal ranks are two. The same tools extend Eq.~\eqref{eq:strict} to corank-two kernels inside a $2\times 2$ product subspace and to matched direct sums of locally independent subspaces (SM Sec.~II~\cite{OurSM}).

For finite-sample two-qubit certification at significance $\alpha \in (0,1)$, fix a unit vector $\ket{v}$ from independent pilot data. Measure $W_v = (\ketbra{v}{v})^{T_B}$ on $n$ copies (sample mean $\widehat{w}$) and the two-copy swap operator on $N$ disjoint pairs. By Hoeffding's inequality~\cite{Hoeffding1963}, observing $\widehat{w} + \sqrt{2\ln(1/\alpha)/n} < 0$ together with at least one $-1$ swap outcome certifies $\gamma(\rho) > 0$ under ideal independent preparations. For dephased Bell pairs $\rho_q = \frac{1}{2}(\ketbra{00}{00} + \ketbra{11}{11} + q\ketbra{00}{11} + q\ketbra{11}{00})$, SM Sec.~IV~\cite{OurSM} finds the exact classical roof $\Esqcl$ on $\operatorname{span}\{\ket{00},\ket{11}\}$ and certifies $\gamma(\rho_q) > 1/50{,}000$ bits across $0.85 \le q \le 0.88$.

\renewcommand{\theequation}{C\arabic{equation}}
\setcounter{equation}{0}
\section*{Appendix C. Antisymmetric bounds and sharing proofs}

For $\alpha_d = P_-/\binom{d}{2}$, we condition the normalized projector onto the $m$-particle antisymmetric subspace $\bigwedge^m\mathbb{C}^d$ on $m - 2$ particles. Choosing $m$ nearest $(d+2)/2$ gives the upper bound
\begin{equation}
U_d = \begin{cases}
\log[(d+2)/d], & d \text{ even}, \\
\tfrac{1}{2}\log[(d+3)/(d-1)], & d \text{ odd},
\end{cases}
\end{equation}
which obeys $dU_d \to 2/\ln 2$. For distillation, Alice applies the POVM $\{\Pi_{ij}/(d-1)\}_{1\le i<j\le d}$ with $\Pi_{ij} = \ketbra{i}{i} + \ketbra{j}{j}$ and announces $(i,j)$, after which Bob projects onto $\Pi_{ij}$. Each success yields a pure singlet with probability $1/[(d-1)\binom{d}{2}]$, so $D(\alpha_d) \ge 1/(d-1)$ and $D(\alpha_d) = \Theta(1/d)$.

To prove the strengthened Corollary~\ref{cor:sharing}, relabel $x_1 \ge \cdots \ge x_r \ge x_{r+1} = 0$. If $x_1 = t = 0$, use a product state; if $x_1 = 0 < t$, apply only the randomized factor below with $s = t$. For $x_1 > 0$, take the pure fully antisymmetric state $\ket{\Omega_d}$ on $\bigwedge^d\mathbb{C}^d$ with $d = r^{2N} + 1$, label one particle $A$, and let $e_j$ be the CEMI between $A$ and any $r^j$ other particles ($0 \le j \le N$). For large $N$, Theorem~\ref{thm:asymptotic} gives $e_0 \ge c/\log d$ ($c > 0$ fixed) while $e_N \le \log d$, so some $j < N$ obeys $1 \le e_{j+1}/e_j \le [(\log d)^2/c]^{1/N} = 1 + o(1)$. Retain $r$ disjoint blocks of $r^j$ partners as $B_1, \dots, B_r$ (total size $r^{j+1} \le r^N$). Because at least $r^N$ disjoint collections of size $r^{j+1}$ fit inside the $r^{2N}$ remaining particles, permutation symmetry and monogamy of $\Esq$~\cite{Koashi2004} bound the block squashed entanglement by $s_{\mathrm{block}} \le (\log d)/r^N$.

Choose an integer $n \ge 1$ with $ne_j \ge x_1$ and form a mixture over $r + 1$ branches distinguished by identical locally readable orthogonal flags. For $1 \le i \le r$, branch $i$ has probability $p_i = (x_i - x_{i+1})/(ne_j)$ and holds $n$ copies of the grouped state with partners $1, \dots, i$ retained and $i+1, \dots, r$ replaced by pure local states; branch $r+1$ has probability $1 - x_1/(ne_j)$ and is product. Convexity and average LOCC monotonicity~\cite{Yang2008} yield $\Ecemi(A:B_h) = x_h$ exactly, collective value $t_0 \in [x_1, x_1 e_{j+1}/e_j]$ (with $t_0 = x_1$ if at most one $x_i > 0$), and $\Esq^{(0)} \le \sum_{i=1}^r p_i n s_{\mathrm{block}} \le (x_1/c)(\log d)^2/r^N \to 0$. Pick $N$ large enough that $\Esq^{(0)} < \epsilon/2$ and (when $t > x_1$) $t_0 < t$. For $s = t - t_0 > 0$, Theorem~\ref{thm:asymptotic} supplies $d'$ with $\Esq(\alpha_{d'})/\Ecemi(\alpha_{d'}) < \epsilon/(2s)$. Pick $m \ge 1$ obeying $m\Ecemi(\alpha_{d'}) \ge s$, and mix $\alpha_{d'}^{\otimes m}$ with a product state using weight $s/[m\Ecemi(\alpha_{d'})]$ and a locally readable binary flag. The resulting state $\theta_{AC}$ satisfies $\Ecemi(A:C)_\theta = s$ and $\Esq(A:C)_\theta < \epsilon/2$. We then encode $C$ with a complete Weyl unitary basis $\{U_\nu\}_{\nu=1}^{L^2}$ ($L = \dim C$)~\cite{Werner2001} via $\mathcal{N}(H) = L^{-2}\sum_\nu U_\nu H U_\nu^\dagger \otimes \ketbra{\nu}{\nu}$, sending the first output to $B_1$ and the key $\nu$ to $B_2$. Every single marginal decouples from $A$ (zero pairwise $\Ecemi$), whereas $B_1 B_2$ can decode $C$ exactly. Tensoring this state with the flagged grouping state achieves $\Ecemi(A:B_i) = x_i$, $\Ecemi(A:B_1\cdots B_r) = t$, and $\Esq(A:B_1\cdots B_r) < \epsilon$.

For a pure tripartite state $\ket{\psi}_{ABC}$, purity implies $I(A:B) + I(A:C) = 2S(A) = 2\Ecemi(A:BC)$, so $\Ecemi(A:B) + \Ecemi(A:C) \le \Ecemi(A:BC)$. Given $x = \Ecemi(A:B) \ge 0$ and $y = \Ecemi(A:C) \ge 0$, tensoring two bipartite pure states of entropies $x$ and $y$ with a generalized Greenberger-Horne-Zeilinger state attains the full interval $[x+y, \infty)$. Finally, fix the central dimension $D = \dim A \ge 2$ while leaving all partner dimensions free, and put $h_D(u) = h(u) + u\log(D-1)$ on $[0, 1 - 1/D]$. This function increases strictly from $0$ to $\log D$. With $\mathrm{SEP}$ the set of separable states, the convex-roof geometric measure $u(\rho) = 1 - \max_{\sigma\in\mathrm{SEP}} F(\rho,\sigma)^2$ obeys $\Ecemi(\rho) \le E_F(\rho) \le h_D(u(\rho)) \le \log D$~\cite{Streltsov2010} and $u(\rho) \le \inf_{\sigma\in\mathrm{SEP}}\norm{\rho-\sigma}_1$~\cite{Fuchs1999}. One-way LOCC faithfulness of $\Esq$~\cite{Brandao2011,Brandao2012,LiWinter2014} and local-to-global distinguishability~\cite{Correa2022} then give $\Esq(\rho) \ge c_0 D^{-2}[h_D^{-1}(\Ecemi(\rho))]^2$ for a universal constant $c_0 > 0$ (SM Sec.~III~\cite{OurSM}). Inserting this bound into $t \ge x_i + \sum_{j\ne i}\Esq(A:B_j)$ restores the quantitative monogamy relation
\begin{equation}
t \ge \max_i \Biggl[x_i + \frac{c_0}{D^2}\sum_{j\ne i} \bigl[h_D^{-1}(x_j)\bigr]^2\Biggr].
\end{equation}

\end{document}


\title{Supplemental Material for ``Separating Squashed Entanglement from Conditional Entanglement of Mutual Information''}

\author{Xingze Qiu}
\email{xingze@tongji.edu.cn}
\affiliation{School of Physics Science and Engineering, Tongji University, Shanghai 200092, China}

\author{Yunguang Han}
\affiliation{College of Computer Science and Technology, Nanjing University of Aeronautics and Astronautics, Nanjing 211106, China}

\author{Jinfu Gu}
\affiliation{School of Physics Science and Engineering, Tongji University, Shanghai 200092, China}

\date{\today}

\maketitle

This Supplemental Material provides complete derivations for all results in the main text and the End Matter. Section~\ref{sec:sm_extract} verifies the split-memory excess identity and finite attainment bounds, proves the memory-dimension-independent classical extraction bound behind Theorem~1 and Appendix~A, and derives the multi-copy and multipartite extensions. Section~\ref{sec:sm_weak} establishes the optimal-support intersection, the sharp corank threshold for entanglement of formation, the arbitrary-rank weak-qubit perturbation and its local-operator test behind Theorem~2 and Appendix~B, additional rank-deficient support classes, and finite-sample two-qubit certification protocols backing Corollary~1. Section~\ref{sec:sm_tree} evaluates the classical cost and multiparticle antisymmetric upper bound, proves Lemma~1 through common-rotation complex interpolation, establishes Theorem~3 with noise robustness and distillation, and completes the proofs of Corollary~2 and the fixed-dimension monogamy bound in Appendix~C. Section~\ref{sec:sm_examples} derives the exact classical squashed entanglement of maximally correlated two-qubit states, certifies a strict quantitative gap for partially dephased Bell pairs across $0.85 \le q \le 0.88$, and bounds the classical-quantum gap of noisy high-dimensional Werner states. Throughout, all logarithms are in base $2$ ($\log = \log_2$), natural logarithms are written as $\ln$, equation numbers without a letter prefix refer to the main text, and numbers prefixed by ``A'', ``B'', or ``C'' refer to the End Matter.

\tableofcontents

\section{Classical Extraction and Extensions}
\label{sec:sm_extract}

This section supplies all proofs behind Theorem~1 (Eqs.~(6)--(8)) and Appendix~A (Eqs.~(A1)--(A4)). We first confirm the excess identity separating split and joint costs, show that copying a classical record achieves $\Esqcl$ with zero excess, and prove a compactness lemma ensuring finite attainment for classical ensembles and one-way measurements. We then establish an angular Lipschitz bound for quantum-classical conditional entropy and construct a binary measurement witness that detects correlations on one memory register. Combining these tools proves Theorem~1 uniformly in both memory dimensions. Finally, we derive the regularized multi-copy equivalence and extend sequential extraction to multipartite total correlation.

\subsection{Classical Copying and Finite Attainment}
\label{subsec:sm_finite}

All physical and auxiliary registers are finite dimensional, while memory dimensions may grow without bound along optimizing sequences. For any state $\omega$ and subsystem $U$ with complement $\bar{U}$, write $\omega_U = \Trsub{\bar{U}}{\omega}$ and $S(U)_\omega = -\Tr(\omega_U \log \omega_U)$. Define the binary entropy by
\begin{equation}
h(v) = -v\log v - (1 - v)\log(1 - v)
\label{eq:sm_bin_ent}
\end{equation}
with $0\log 0 = 0$, the Schatten $p$-norm by $\norm{H}_p = (\Tr\abs{H}^p)^{1/p}$ for $1 \le p < \infty$, and the operator norm by $\norm{H}_\infty$. Write $m(\sigma) = I(A:B)_\sigma / 2$ so that Eq.~(3) reads $\Esqcl(\rho) = \min_{\sum_z p_z \sigma^z = \rho} \sum_z p_z m(\sigma^z)$. For any split extension $\omega_{ABXY}$ of $\rho_{AB}$, set $E = XY$ and put
\begin{align}
2s_\omega &= I(A:B|XY)_\omega, &
2c_\omega &= I(AX:BY)_\omega - I(X:Y)_\omega, \nonumber \\
\delta_X &= I(A:Y|X)_\omega, &
\delta_Y &= I(B:X|Y)_\omega.
\label{eq:sm_defs}
\end{align}
Rewriting both unoptimized costs in conditional entropies gives
\begin{align}
2c_\omega &= S(A|X)_\omega + S(B|Y)_\omega - S(AB|XY)_\omega, \nonumber \\
2s_\omega &= S(A|XY)_\omega + S(B|XY)_\omega - S(AB|XY)_\omega.
\label{eq:sm_cond_expand}
\end{align}
Subtracting the second line from the first cancels $-S(AB|XY)_\omega$ and yields Eq.~(4),
\begin{equation}
2(c_\omega - s_\omega) = \qty[S(A|X)_\omega - S(A|XY)_\omega] + \qty[S(B|Y)_\omega - S(B|XY)_\omega] = \delta_X + \delta_Y.
\label{eq:sm_excess_check}
\end{equation}

To confirm $\Ecemi \le \Esqcl$ in Eq.~(5), take any finite convex decomposition $\rho_{AB} = \sum_z p_z \sigma_{AB}^z$ and copy the classical label $z$ into orthogonal memory states on both $X$ and $Y$,
\begin{equation}
\omega_{ABXY} = \sum_z p_z \sigma_{AB}^z \otimes \ketbra{z}{z}_X \otimes \ketbra{z}{z}_Y.
\label{eq:sm_copy_ext}
\end{equation}
For any block-diagonal state, the von Neumann entropy equals the Shannon entropy $H(Z) = -\sum_z p_z \log p_z$ plus the weighted average of the block entropies. Consequently $S(X)_\omega = S(Y)_\omega = S(XY)_\omega = H(Z)$, so $I(X:Y)_\omega = H(Z)$. Evaluating $S(AX)_\omega$, $S(BY)_\omega$, and $S(ABXY)_\omega$ in the same way yields
\begin{equation}
I(AX:BY)_\omega = H(Z) + \sum_z p_z I(A:B)_{\sigma^z}.
\label{eq:sm_copy_mi}
\end{equation}
Subtracting $I(X:Y)_\omega$ and dividing by $2$ gives $c_\omega = \sum_z p_z m(\sigma^z)$. Moreover, $S(A|X)_\omega = S(A|XY)_\omega = \sum_z p_z S(A)_{\sigma^z}$ and symmetrically for $B$, so $\delta_X = \delta_Y = 0$ and $\Ecemi(\rho) \le \Esqcl(\rho)$.

A single compactness lemma establishes finite attainment for both Eq.~(3) and one-way classical correlation. Let $\mathcal{K}$ be a compact subset of an $n$-dimensional real affine space, let $\psi\colon \mathcal{K} \to \mathbb{R}$ be continuous, and fix $x_0 \in \operatorname{conv}\mathcal{K}$. Because the graph $\{(x, \psi(x)) \colon x \in \mathcal{K}\} \subset \mathbb{R}^{n+1}$ is compact, Carath\'{e}odory's theorem ensures that its convex hull is compact. The vertical slice above $x_0$ is therefore a nonempty compact interval whose minimum is attained as a convex combination of at most $n + 2$ graph points. If more than $n + 1$ positive weights remain, the points $\{x_k\} \subset \mathcal{K}$ are affinely dependent, so there exist real numbers $\{a_k\}$, not all zero, obeying
\begin{equation}
\sum_k a_k = 0, \qquad \sum_k a_k x_k = 0.
\label{eq:sm_affine}
\end{equation}
Shifting the weights to $p_k(t) = p_k + t a_k$ preserves normalization and the mean $x_0$ for small positive and negative $t$. Because the average cost $\sum_k p_k(t)\psi(x_k)$ is affine in $t$, optimality at $t = 0$ forces $\sum_k a_k \psi(x_k) = 0$. Moving $t$ until one weight reaches zero removes one point without changing the optimal value. Repeating this elimination leaves at most $n + 1$ points.

For a state $\rho$ of rank $r$, every positive-weight component $\sigma^z$ in $\rho = \sum_z p_z \sigma^z$ obeys $p_z \sigma^z \le \rho$, so $\ker\rho \subseteq \ker\sigma^z$ and hence $\supp\sigma^z \subseteq \supp\rho$. The density operators supported on $\supp\rho$ form a compact subset of the real affine space of unit-trace Hermitian operators on $\supp\rho$, which has dimension $n = r^2 - 1$. Applying the lemma with $\psi = m$ proves that Eq.~(3) is attained using at most $r^2$ mixed components. Restricting $\mathcal{K}$ to pure states on $\supp\rho$ preserves the affine constraint dimension $r^2 - 1$ and gives the same $r^2$ bound for $E_F(\rho)$.

For any bipartite state $\tau_{RU}$ with $\dim R = d$ and $\dim U = d_U$, define the maximal one-way classical correlation~\cite{Henderson2001,Ollivier2001}
\begin{equation}
J(R:U)_\tau = \sup_{\mathcal{M}\colon U \to Z} I(R:Z),
\label{eq:sm_J_def}
\end{equation}
optimized over finite-outcome positive operator-valued measures (POVMs) on $U$ while leaving $R$ untouched. Spectral decomposition splits every POVM effect into positive multiples of rank-one projectors. Merging those finer outcomes back into the original labels is a classical channel that cannot increase $I(R:Z)$ by data processing~\cite{Lindblad1975}, so rank-one POVMs suffice. Rank-one effects $E_k = t_k P_k$ ($t_k > 0$) sum to $I_U$ if and only if $q_k = t_k / d_U$ form a probability distribution with mean $\sum_k q_k P_k = I_U / d_U$. For each rank-one projector $P$ on $\mathcal{H}_U$, set $b(P) = \Tr(\tau_U P)$ and define
\begin{equation}
\tau_R^P = \frac{\Trsub{U}{(I_R \otimes P)\tau_{RU}}}{b(P)}, \qquad
\psi(P) = d_U b(P)\,S(\tau_R^P)
\label{eq:sm_payoff}
\end{equation}
whenever $b(P) > 0$, with $\psi(P) = 0$ when $b(P) = 0$. Since $0 \le S(\tau_R^P) \le \log d$ is bounded, $\psi(P) \to 0$ continuously as $b(P) \to 0$. Thus $\psi$ is continuous on the compact manifold of rank-one projectors (real affine dimension $d_U^2 - 1$), and $S(R|Z) = \sum_k q_k \psi(P_k)$. Applying the compactness lemma minimizes $S(R|Z)$ and maximizes $I(R:Z) = S(R) - S(R|Z)$ with at most $d_U^2$ outcomes. No uniform bound on this outcome count is needed below.

\subsection{Angular Continuity and Joint-Measurement Gain}

For density operators $\xi$ and $\zeta$, write the trace distance as $T(\xi,\zeta) = \frac{1}{2}\norm{\xi - \zeta}_1$, the root fidelity as $F(\xi,\zeta) = \norm{\sqrt{\xi}\sqrt{\zeta}}_1$, and the quantum relative entropy as
\begin{equation}
\Drel(\xi \Vert \zeta) = \Tr\qty[\xi(\log\xi - \log\zeta)]
\label{eq:sm_rel_def}
\end{equation}
when $\supp\xi \subseteq \supp\zeta$, and $+\infty$ otherwise. Trace distance and root fidelity obey the Fuchs-van de Graaf inequality $T \le \sqrt{1 - F^2}$~\cite{Fuchs1999}. For states $\xi_{RU}$ and $\zeta_{RU}$ with $\dim R = d$, the Alicki-Fannes-Winter uniform continuity bound~\cite{Alicki2004,Winter2016} states
\begin{align}
\abs{S(R|U)_\xi - S(R|U)_\zeta} &\le f_d\qty(T(\xi_{RU}, \zeta_{RU})), \nonumber \\
f_d(v) &= 2v\log d + (1+v)\log(1+v) - v\log v,
\label{eq:sm_fd}
\end{align}
with $f_d(0) = 0$. Differentiating on $(0, 1]$ gives $f_d'(v) = 2\log d + \log[(1+v)/v] > 0$ and $f_d''(v) = -[v(1+v)\ln 2]^{-1} < 0$, so $f_d$ is continuous, strictly increasing, and strictly concave on $[0, 1]$, independent of $\dim U$. Whenever $\xi_R = \zeta_R$, Eq.~\eqref{eq:sm_fd} also bounds $\abs{I(R:U)_\xi - I(R:U)_\zeta}$.

Consider any tripartite state $\tau_{RXY}$ with $\dim R = d$, and set $\delta = I(R:Y|X)_\tau$ and $\lambda = J(R:XY)_\tau - J(R:X)_\tau$. Approximate quantum Markov recovery~\cite{Fawzi2015,Junge2018} supplies a completely positive trace-preserving (CPTP) channel $\mathcal{R}\colon X \to XY$ obeying
\begin{equation}
F\qty(\tau_{RXY}, (\id_R \otimes \mathcal{R})\tau_{RX}) \ge 2^{-\delta/2}.
\label{eq:sm_rec_fid}
\end{equation}
Apply any finite-outcome measurement $\mathcal{M}\colon XY \to Z'$ to both $\tau_{RXY}$ and $\tilde{\tau}_{RXY} = (\id_R \otimes \mathcal{R})\tau_{RX}$. Trace preservation keeps the marginal $\tau_R$ identical on both sides, while fidelity cannot decrease under $\mathcal{M}$. Because $\mathcal{M} \circ \mathcal{R}$ acts on $X$ alone, we have $I(R:Z')_{\tilde{\tau}} \le J(R:X)_\tau$.

To obtain a sharp small-$\delta$ rate, we use the Lipschitz continuity of quantum-classical conditional entropy in the angular distance $\arccos F$~\cite{Liu2023} and verify the explicit constant $L_d = 4\sqrt{d}/(e\ln 2)$, where $e$ is Euler's number. Take two quantum-classical states $\sum_z P_z \otimes \ketbra{z}{z}$ and $\sum_z Q_z \otimes \ketbra{z}{z}$ sharing $Z'$ with $\dim R = d$. Replacing each positive semidefinite block $P_z$ and $Q_z$ by its eigenvalues sorted in decreasing order defines classical joint distributions $P(i,z)$ and $Q(i,z)$ with the exact same conditional entropies. Writing $\norm{\sqrt{P_z}\sqrt{Q_z}}_1 = \max_U \abs{\Tr(U\sqrt{P_z}\sqrt{Q_z})}$ over unitaries $U$ and applying von Neumann's singular-value trace inequality gives
\begin{equation}
\norm{\sqrt{P_z}\sqrt{Q_z}}_1 \le \sum_{i=1}^d \sqrt{P(i,z)\,Q(i,z)}.
\label{eq:sm_sv_fid}
\end{equation}
Summing over $z$ shows that the unit vectors $v_{iz} = \sqrt{P(i,z)}$ and $w_{iz} = \sqrt{Q(i,z)}$ in the nonnegative orthant have inner product $v \cdot w \ge F$. The shortest spherical arc connecting them therefore stays inside the nonnegative orthant and has length $\theta = \arccos(v \cdot w) \le \arccos F$. For the natural-logarithm conditional entropy
\begin{equation}
H_e(R|Z') = -\sum_{i,z} v_{iz}^2 \ln\frac{v_{iz}^2}{P(z)}, \qquad P(z) = \sum_{j=1}^d v_{jz}^2,
\label{eq:sm_He_def}
\end{equation}
direct differentiation on the positive interior gives
\begin{equation}
\frac{\partial H_e}{\partial v_{iz}} = -2v_{iz}\ln P(i|z) - 2v_{iz} + 2v_{iz}\sum_{k=1}^d \frac{v_{kz}^2}{P(z)} = -2v_{iz}\ln P(i|z),
\label{eq:sm_He_deriv}
\end{equation}
because $\sum_k v_{kz}^2 / P(z) = 1$. Using $\max_{0 \le u \le 1} u\ln^2 u = 4/e^2$ inside each branch $z$ yields
\begin{equation}
\norm{\nabla H_e}_2^2 = 4\sum_z P(z)\sum_{i=1}^d P(i|z)\qty[\ln P(i|z)]^2 \le \frac{16d}{e^2}.
\label{eq:sm_Ld_grad}
\end{equation}
Integrating along the spherical arc and dividing by $\ln 2$ gives
\begin{equation}
\abs{S(R|Z')_P - S(R|Z')_Q} \le L_d \arccos F,
\label{eq:sm_ang_lip}
\end{equation}
which extends to boundary zeros by continuity.

Integrating $\tan s \ge s$ on $[0, v]$ ($v \in [0, \pi/2)$) gives $-\ln(\cos v) \ge v^2/2$, or $\cos v \le e^{-v^2/2}$. Setting $v = \arccos(2^{-\delta/2})$ yields $e^{-(\delta\ln 2)/2} \le e^{-v^2/2}$ and hence $\arccos(2^{-\delta/2}) \le \sqrt{\delta\ln 2}$. Combining Eqs.~\eqref{eq:sm_fd} and \eqref{eq:sm_ang_lip} and taking the supremum over $\mathcal{M}$ proves Eq.~(A1),
\begin{equation}
0 \le \lambda \le g_d(\delta), \qquad
g_d(\delta) = \min\qty{f_d\qty(\sqrt{1 - 2^{-\delta}}),\, L_d\sqrt{\delta\ln 2}}.
\label{eq:sm_lambda_angle}
\end{equation}
Thus $g_d(\delta) = O_d(\sqrt{\delta})$ as $\delta \downarrow 0$, independent of $\dim X$ and $\dim Y$.

\subsection{Binary Correlation Witness and Proof of Theorem~1}

We next show that any trace-distance correlation between a $d$-dimensional reference $R$ and memory $Y$ can be detected by a binary projective measurement acting solely on $Y$. For any state $\xi_{RY}$, define
\begin{equation}
\Xi = \xi_{RY} - \xi_R \otimes \xi_Y, \qquad
u = T(\xi_{RY}, \xi_R \otimes \xi_Y) = \frac{1}{2}\norm{\Xi}_1.
\label{eq:sm_Xi}
\end{equation}
Equip $\mathcal{H}_R$ with the Hilbert-Schmidt orthogonal Hermitian basis $\{H_j\}_{j=1}^{d^2}$ formed by the $d$ diagonal projectors $\ketbra{a}{a}$ (eigenvalue $1$) and the $d(d-1)$ off-diagonal Hermitian matrices $\ketbra{a}{b} + \ketbra{b}{a}$ and $i(\ketbra{b}{a} - \ketbra{a}{b})$ for $a < b$ (nonzero eigenvalues $\pm 1$). Every element obeys $\norm{H_j}_\infty = 1$ and $\norm{H_j}_1 = \Tr(H_j^2)$. Expanding $\Xi$ in this basis yields
\begin{equation}
\Xi = \sum_{j=1}^{d^2} \frac{H_j}{\Tr(H_j^2)} \otimes K_j, \qquad
K_j = \Trsub{R}{(H_j \otimes I_Y)\Xi},
\label{eq:sm_basis_exp}
\end{equation}
where each $K_j$ is Hermitian by cyclicity of the partial trace on $R$. By the triangle inequality,
\begin{equation}
2u = \norm{\Xi}_1 \le \sum_{j=1}^{d^2} \frac{\norm{H_j}_1}{\Tr(H_j^2)}\norm{K_j}_1
= \sum_{j=1}^{d^2} \norm{K_j}_1 \le d^2 \max_{1 \le j \le d^2} \norm{K_j}_1.
\label{eq:sm_norm_sum}
\end{equation}
Select $j^*$ attaining the maximum, so $\norm{K_{j^*}}_1 \ge 2u/d^2$, and measure the sign of $K_{j^*}$ on $Y$ via the binary projective measurement $\{\Pi_+, \Pi_-\}$ (assigning the kernel of $K_{j^*}$ to $\Pi_+$), producing classical outcome $W \in \{+,-\}$. To lower bound the post-measurement trace distance, introduce the analytical witness observable $W_{\mathrm{obs}} = H_{j^*} \otimes (\ketbra{+}{+} - \ketbra{-}{-})$, which obeys $\norm{W_{\mathrm{obs}}}_\infty = 1$ and requires no physical measurement on $R$. Direct evaluation gives
\begin{equation}
\Tr\qty[W_{\mathrm{obs}}(\xi_{RW} - \xi_R \otimes \xi_W)]
= \Trsub{Y}{(\Pi_+ - \Pi_-)K_{j^*}} = \norm{K_{j^*}}_1 \ge \frac{2u}{d^2}.
\label{eq:sm_duality}
\end{equation}
Trace-norm duality $\norm{\Delta}_1 = \max_{\norm{O}_\infty \le 1} \Tr(O\Delta)$ implies $T(\xi_{RW}, \xi_R \otimes \xi_W) \ge u/d^2$, and the quantum Pinsker inequality in bits $\Drel(\xi\Vert\zeta) \ge (2/\ln 2)T(\xi,\zeta)^2$~\cite{Wilde2017} yields
\begin{equation}
I(R:W)_\xi = \Drel(\xi_{RW} \Vert \xi_R \otimes \xi_W) \ge \frac{2u^2}{d^4\ln 2}.
\label{eq:sm_witness}
\end{equation}
The local distinguishability bound of Corr\^{e}a, Lami, and Palazuelos~\cite{Correa2022} sharpens the dimensional scaling from $d^4$ to $O(d^2)$ in Eq.~\eqref{eq:sm_witness}, though the self-contained bound above suffices here.

Now apply an optimal finite measurement $\mathcal{M}\colon X \to Z$ attaining $J(R:X)_\tau$ to the original memory $X$. For each positive-probability outcome $z$, let $u_z$ be the product trace distance of the conditional state $\xi_{RY}^z$, and apply the binary sign measurement of Eq.~\eqref{eq:sm_witness} on $Y$ adaptively according to $z$. Because $(Z, W)$ forms a single joint measurement on $XY$, the chain rule gives
\begin{equation}
\frac{2}{d^4\ln 2} \sum_z p_z u_z^2 \le I(R:W|Z) = I(R:ZW) - J(R:X)_\tau \le \lambda \le g_d(\delta).
\label{eq:sm_mean_u2}
\end{equation}
We apply Eq.~\eqref{eq:sm_fd} to each branch, invoke concavity of $f_d$, and use the root-mean-square bound $\sum_z p_z u_z \le \min\{1, \sqrt{\sum_z p_z u_z^2}\}$ to obtain Eq.~(A2),
\begin{align}
I(R:Y|Z) &\le \sum_z p_z f_d(u_z) \le f_d\qty(\sum_z p_z u_z) \le \eta_d(\delta), \nonumber \\
\eta_d(\delta) &= f_d\qty(\min\qty{1,\, d^2\sqrt{\frac{\ln 2}{2}\,g_d(\delta)}}).
\label{eq:sm_eta_final}
\end{align}
Because $g_d(\delta) = O_d(\sqrt{\delta})$ and $f_d(v) = O_d(v\log(1/v))$, we have $\eta_d(\delta) = O_d(\delta^{1/4}\log(1/\delta))$ as $\delta \downarrow 0$, independent of $\dim X$, $\dim Y$, and the outcome count.

Finally, set $R = A$ (exchanging $A$ and $B$ if needed so $\dim A = d$) and let $\theta_{ABYZ}$ be the post-measurement state after measuring $X \to Z$. Discarding $Y$ leaves a classical extension $Z$ with cost at least $2\Esqcl(\rho)$. By strong subadditivity and the chain rule, adding $Y$ alongside $B$ cannot decrease $I(A:B|Z)_\theta$. Because operations on a conditioning register can raise conditional mutual information, we move $Z$ out of the conditioning slot via the chain rule $I(A:B|YZ)_\theta \le I(AZ:B|Y)_\theta$, then apply data processing on $AX \to AZ$ at fixed $Y$ and substitute Eq.~\eqref{eq:sm_excess_check} to prove Eq.~(8),
\begin{align}
2\Esqcl(\rho) &\le I(A:B|Z)_\theta \le I(A:BY|Z)_\theta = I(A:Y|Z)_\theta + I(A:B|YZ)_\theta \nonumber \\
&\le \eta_d(\delta_X) + I(AZ:B|Y)_\theta
\le \eta_d(\delta_X) + I(AX:B|Y)_\omega
= \eta_d(\delta_X) + 2c_\omega - \delta_X.
\label{eq:sm_record}
\end{align}
Along any sequence of split extensions with $c_\omega \to \Ecemi(\rho)$, Eq.~\eqref{eq:sm_excess_check} and $s_\omega \ge \Esq(\rho)$ give $0 \le \delta_X \le 2(c_\omega - \Esq)$. Continuity and monotonicity of $\eta_d$ yield
\begin{equation}
0 \le \gamma \le G \le \gamma + \frac{1}{2}\max_{0 \le u \le 2\gamma}\qty[\eta_d(u) - u]
\le \gamma + \frac{1}{2}\eta_d(2\gamma),
\label{eq:sm_thm1_done}
\end{equation}
which proves Theorem~1 (Eqs.~(6) and (7)) with $\varepsilon_d(t) = \eta_d(2t)/2$ without assuming attainment of $\Ecemi(\rho)$. If the optimal measurement on $X$ is replaced by a finite measurement within tolerance $\epsilon > 0$ of $J(A:X)$, one simply adds $\epsilon$ to $\lambda$ before sending $\epsilon \downarrow 0$.

\subsection{Regularized Conditioning and Multipartite Extensions}

We now verify Eqs.~(A3) and (A4). Tensoring optimal classical decompositions for $\rho^{\otimes m}$ and $\rho^{\otimes n}$ gives a valid decomposition of $\rho^{\otimes(m+n)}$, so $\Esqcl$ is subadditive, $\Esqcl(\rho^{\otimes(m+n)}) \le \Esqcl(\rho^{\otimes m}) + \Esqcl(\rho^{\otimes n})$. Fekete's lemma therefore guarantees existence of the regularized limit $\Esq^{\mathrm{cl},\infty}(\rho) = \lim_{n\to\infty} \Esqcl(\rho^{\otimes n})/n$. Because $\Esq$ and $\Ecemi$ are additive on tensor products~\cite{Christandl2004,Yang2008}, applying Eq.~(5) to $\rho^{\otimes n}$ gives $\Ecemi(\rho) \le \Esqcl(\rho^{\otimes n})/n \le \Esqcl(\rho)$. Subtracting $\Esq(\rho)$ proves Eq.~(A3),
\begin{equation}
\gamma(\rho) \le \frac{1}{n}\Esqcl(\rho^{\otimes n}) - \Esq(\rho) \le G(\rho)
\label{eq:sm_reg}
\end{equation}
for every $n \ge 1$. Sending $n \to \infty$ gives $\gamma(\rho) \le \Esq^{\mathrm{cl},\infty}(\rho) - \Esq(\rho) \le G(\rho)$, so Theorem~1 forces $\Esq^{\mathrm{cl},\infty}(\rho) = \Esq(\rho)$ if and only if $\Esqcl(\rho) = \Esq(\rho)$, without assuming additivity of $\Esqcl$. Under the normalization of Ref.~\cite{Mazzola2026}, the asymptotic replica mutual information equals $\Esq^{\mathrm{cl},\infty}(\rho)$ while its symmetric version equals $\Esqcl(\rho)$, and half the asymptotic broadcast mutual information~\cite{Piani2009} also lies between $\Ecemi$ and $\Esq^{\mathrm{cl},\infty}$. All of these quantities therefore coincide with $\Esq$ on the exact same set of states.

The same extraction method extends to the total-correlation versions of multipartite squashed entanglement and CEMI~\cite{Yang2008,Yang2009,Wilde2015,WildeSep}. For $m \ge 2$ parties, write $A = A_1\cdots A_m$, $X = X_1\cdots X_m$, and use subscript $-i$ for all subsystems other than $i$. On a split extension $\omega_{AX}$, define
\begin{align}
2s &= \sum_{i=1}^m S(A_i|X) - S(A|X), &
2c &= \sum_{i=1}^m S(A_i|X_i) - S(A|X), \nonumber \\
2(c - s) &= \sum_{i=1}^m \delta_i, &
\delta_i &= I(A_i:X_{-i}|X_i).
\label{eq:sm_multi_defs}
\end{align}
Let $E_{\mathrm{sq}}^{(m)}$ and $E_I^{(m)}$ denote the infima of $s$ and $c$, let $E_{\mathrm{cl}}^{(m)}$ be the minimum of $s$ over classical $X$, and set $\gamma_m = E_I^{(m)} - E_{\mathrm{sq}}^{(m)}$ and $G_m = E_{\mathrm{cl}}^{(m)} - E_{\mathrm{sq}}^{(m)}$. At $m = 2$, Eq.~\eqref{eq:sm_multi_defs} reduces to Eqs.~(1)--(4).

We measure $X_1, \dots, X_{m-1}$ one by one into classical outcomes $Z_1, \dots, Z_{m-1}$. At step $i$, we apply a local measurement on $X_i$ chosen solely from the original marginal $\omega_{A_i X_i}$ to attain $J(A_i:X_i)_\omega$, and let $X_{-i}$ denote all remaining memories together with previous outcomes. Using the chain rule $S(A|X) = S(A_i|X) + S(A_{-i}|A_i X)$, we obtain
\begin{equation}
I(A_i X_i : A_{-i} | X_{-i}) = S(A_{-i}|X_{-i}) - S(A_{-i}|A_i X) = S(A_{-i}|X_{-i}) + S(A_i|X) - S(A|X),
\label{eq:sm_multi_id}
\end{equation}
which rearranges $2c$ as
\begin{equation}
2c = \delta_i + I(A_i X_i : A_{-i} | X_{-i}) + \sum_{j \neq i} S(A_j|X_j) - S(A_{-i}|X_{-i}).
\label{eq:sm_multi_split}
\end{equation}
Only the first two terms depend on $X_i$. Under $X_i \to Z_i$, the second term cannot increase by data processing on the first slot at fixed $X_{-i}$. Because earlier measurements acted solely on memories other than $X_i$, data processing on the second slot of conditional mutual information ensures that the pre-measurement $\delta_i$ never exceeds its original value $\delta_i(\omega)$ on $\omega$. Equation~\eqref{eq:sm_eta_final} therefore bounds the post-measurement first term by $\eta_{\dim A_i}(\delta_i(\omega))$, so $2c$ increases by at most $\eta_{\dim A_i}(\delta_i(\omega))$ at step $i$.

Collect all outcomes into $Z = Z_1\cdots Z_{m-1}$. After step $m - 1$, the split cost and the classical cost obtained by discarding $X_m$ are
\begin{align}
2c_{\mathrm{last}} &= \sum_{i=1}^{m-1} S(A_i|Z_i) + S(A_m|X_m) - S(A|ZX_m), \nonumber \\
2c_{\mathrm{cl}} &= \sum_{i=1}^m S(A_i|Z) - S(A|Z).
\label{eq:sm_multi_costs}
\end{align}
Subtracting the two expressions and using $I(A:X_m|Z) \ge I(A_m:X_m|Z) = S(A_m|Z) - S(A_m|ZX_m)$ yields
\begin{align}
2c_{\mathrm{cl}} - 2c_{\mathrm{last}}
&= \sum_{i=1}^{m-1}\qty[S(A_i|Z) - S(A_i|Z_i)] + S(A_m|Z) - S(A_m|X_m) - I(A:X_m|Z) \nonumber \\
&\le \sum_{i=1}^{m-1}\qty[S(A_i|Z) - S(A_i|Z_i)] + S(A_m|ZX_m) - S(A_m|X_m) \le 0,
\label{eq:sm_multi_last}
\end{align}
where every difference is nonpositive by strong subadditivity. Summing all $m - 1$ increments, using $\delta_i(\omega) \le 2(c - E_{\mathrm{sq}}^{(m)})$, and passing to a minimizing sequence proves Eq.~(A4),
\begin{equation}
\gamma_m \le G_m \le \gamma_m + \frac{1}{2}\sum_{i=1}^{m-1} \eta_{\dim A_i}(2\gamma_m).
\label{eq:sm_multi_bound}
\end{equation}
Assigning the largest physical system to party $m$ omits it from the error modulus, and compactness again guarantees finite classical attainment whenever $\gamma_m = 0$.

\section{Support Constraints, Weak Coupling, and Two-Qubit Tests}
\label{sec:sm_weak}

This section supplies complete proofs supporting Theorem~2 (Eqs.~(9)--(12)), Corollary~1 (Eq.~(13)), and Appendix~B (Eq.~(B1)). We first prove the optimal-support intersection by perturbing a minimizing ensemble and establish the sharp corank threshold $\Delta \le 2$ for $\Esqcl < E_F$. Next we construct the arbitrary-rank weak-qubit extension, expand its conditional mutual information via congruence factorization and eigenvalue interlacing, and prove its equivalence to Eq.~(12). We then verify all support classes in Theorem~2 along with two broader rank-deficient families, and conclude with finite-sample two-qubit certification protocols.

\subsection{Optimal Classical Supports and Corank Thresholds}
\label{subsec:sm_contact}

Let $\rho = \sum_j p_j \sigma^j$ be a finite decomposition attaining $\Esqcl(\rho)$ in Eq.~(3), with every $p_j > 0$. Fix one component $\sigma = \sigma^{j_0}$ of weight $p > 0$, and put $\mathcal{R} = \supp\rho$, $\mathcal{V} = \supp\rho_A \otimes \supp\rho_B$, $\mathcal{S} = \supp\sigma$, and $\mathcal{T} = \supp\sigma_A \otimes \supp\sigma_B$. Because $p\sigma \le \rho$, taking partial traces gives $p\sigma_A \le \rho_A$ and $p\sigma_B \le \rho_B$, so $\mathcal{S} \subseteq \mathcal{R} \cap \mathcal{T}$ and $\mathcal{T} \subseteq \mathcal{V}$.

Suppose for contradiction that $\mathcal{S}$ is strictly smaller than $\mathcal{R} \cap \mathcal{T}$. Pick a unit vector $\ket{v} \in \mathcal{R} \cap \mathcal{T}$ orthogonal to $\mathcal{S}$, and set $V = \ketbra{v}{v}$. Since $\rho$ is strictly positive on $\mathcal{R}$ and its smallest positive eigenvalue obeys $\lambda_{\min}^+(\rho) \le 1$, choose $\kappa > 1/\lambda_{\min}^+(\rho) \ge 1$. Then $\kappa\rho - V \ge 0$ with positive trace $\kappa - 1$. For $0 < t < 1/\kappa$, rescale all ensemble weights by $1 - \kappa t$, add $tV$ to the unnormalized branch $(1 - \kappa t)p\sigma$, and append the normalized residual state $\tau_{\mathrm{res}} = (\kappa\rho - V)/(\kappa - 1)$ with positive weight $t(\kappa - 1)$. Summing all branches gives $(1 - \kappa t)\rho + tV + t(\kappa\rho - V) = \rho$, while the weights sum to $(1 - \kappa t) + t + t(\kappa - 1) = 1$. The altered branch has weight $p_t = (1 - \kappa t)p + t$ and normalized state $\sigma_t = (1 - u)\sigma + uV$ with $u = t/p_t$, obeying $p_t(1 - u) = (1 - \kappa t)p$.

Because $\ket{v} \in \mathcal{T}$, both marginals $(\sigma_t)_A$ and $(\sigma_t)_B$ stay strictly positive on their original supports $\supp\sigma_A$ and $\supp\sigma_B$. Smoothness of von Neumann entropy on strictly positive states gives $S((\sigma_t)_A) = S(\sigma_A) + O(u)$ and $S((\sigma_t)_B) = S(\sigma_B) + O(u)$, so $p_t S((\sigma_t)_A) = p S(\sigma_A) + O(t)$ and similarly for $B$. In contrast, orthogonality $\ket{v} \perp \mathcal{S}$ creates a new joint eigenvalue $u$, giving $S(\sigma_t) = (1 - u)S(\sigma) + h(u)$ and hence $p_t S(\sigma_t) = (1 - \kappa t)p S(\sigma) + p_t h(u)$. Since rescaling the unchanged branches and adding the residual branch alter the average cost only by $O(t)$, the total change in the average of $m$ equals
\begin{equation}
-\frac{p_t}{2}h(u) + O(t) = -\frac{t}{2}\log(1/t) + O(t) < 0
\label{eq:sm_support_drop}
\end{equation}
for small $t > 0$, contradicting optimality of the ensemble. Therefore $\mathcal{S} = \mathcal{R} \cap \mathcal{T}$. Since $\mathcal{R} + \mathcal{T} \subseteq \mathcal{V}$, dimension counting gives
\begin{align}
\mathcal{S} &= \mathcal{R} \cap \mathcal{T}, \label{eq:sm_contact} \\
\Delta(\sigma) &= \dim\mathcal{T} - \dim(\mathcal{R} \cap \mathcal{T})
= \dim(\mathcal{R} + \mathcal{T}) - \dim\mathcal{R}
\le \dim\mathcal{V} - \dim\mathcal{R} = \Delta(\rho),
\label{eq:sm_corank_proof}
\end{align}
proving Eq.~(11) and corank monotonicity.

Two consequences follow directly. First, if even one positive-weight component $\sigma$ admits an extension $\omega_{ABE}$ obeying $I(A:B|E)_\omega < 2m(\sigma)$ (without assuming attainment of $\Esq(\sigma)$), attaching that extension to branch $\sigma$ and trivial extensions to all other branches alongside the classical label $j$ gives
\begin{equation}
\Esq(\rho) \le \sum_j p_j \Esq(\sigma^j) < \sum_j p_j m(\sigma^j) = \Esqcl(\rho),
\label{eq:sm_transfer}
\end{equation}
and Theorem~1 enforces $\Esq(\rho) < \Ecemi(\rho)$. Second, if every entangled component of every minimizing classical ensemble is mixed, then $\Esqcl(\rho) < E_F(\rho)$, because otherwise a minimizing pure ensemble for $E_F$ (Sec.~\ref{subsec:sm_finite}) would also minimize $\Esqcl$ and contain a pure entangled component. Since any pure entangled state of Schmidt rank $s \ge 2$ has $\Delta = s^2 - 1 \ge 3$, Eq.~\eqref{eq:sm_corank_proof} yields
\begin{equation}
\rho \text{ entangled},\quad \Delta(\rho) \le 2 \quad \Longrightarrow \quad \Esqcl(\rho) < E_F(\rho).
\label{eq:sm_ef_delta2}
\end{equation}
This threshold is sharp. On $\mathbb{C}^2 \otimes \mathbb{C}^3$, take
\begin{equation}
\rho = p\ketbra{\Phi^+}{\Phi^+} + (1-p)\frac{I_A}{2} \otimes \ketbra{2}{2}_B, \qquad
\ket{\Phi^+} = \frac{\ket{00} + \ket{11}}{\sqrt{2}}, \qquad 0 < p < 1.
\label{eq:sm_flag_sharp}
\end{equation}
Its ranks on $A$, $B$, and $AB$ are $2$, $3$, and $3$, giving $\Delta(\rho) = 3$. Measuring whether $B$ occupies $\ket{2}$ or $\operatorname{span}\{\ket{0}, \ket{1}\}$ distills $p$ Bell pairs per copy without disturbing $\ket{\Phi^+}$, while refining the second term into product states gives $E_F(\rho) \le p$. Hence $D = \Esq = \Ecemi = \Esqcl = E_F = p$~\cite{Christandl2004}.

\subsection{Weak Qubit Extension and Local-Operator Test}
\label{subsec:sm_pert}

We extend the full-rank perturbation of Lami~\cite{Lami2026PPT} to an arbitrary state $\sigma$ with support $\mathcal{S}$ and orthogonal projector $P$. Work inside $\mathcal{T} = \supp\sigma_A \otimes \supp\sigma_B$, taking every inverse $\sigma_U^{-1}$ ($U \in \{A, B, AB\}$) on $\supp\sigma_U$. Choose any traceless $M = PMP$ and a fixed constant $a > \norm{\sigma^{-1/2}M\sigma^{-1/2}}_\infty^2$, and define the qubit extension in Eq.~(B1) on $\mathcal{S} \otimes \mathcal{H}_E$ by
\begin{equation}
\omega(t) = \begin{pmatrix} (1 - at)\sigma & \sqrt{t}\,M \\ \sqrt{t}\,M^\dagger & at\sigma \end{pmatrix}.
\label{eq:sm_omega_t}
\end{equation}
Its $AB$ marginal equals $\sigma$ identically for all $t$, so $I(A:B)_{\omega(t)} = I(A:B)_\sigma$ remains fixed while $I(A:B|E)_{\omega(t)}$ varies. Writing $\tilde{M} = \sigma^{-1/2} M \sigma^{-1/2}$ on $\mathcal{S}$, we have $M^\dagger \sigma^{-1} M = \sigma^{1/2} \tilde{M}^\dagger \tilde{M} \sigma^{1/2} \le \norm{\tilde{M}}_\infty^2 \sigma$. For small $t > 0$ obeying $a(1 - at) > \norm{\tilde{M}}_\infty^2$, both $(1 - at)\sigma$ and its Schur complement $t[a\sigma - (1 - at)^{-1}M^\dagger\sigma^{-1}M]$ are strictly positive on $\mathcal{S}$, so $\omega(t)$ is a valid quantum state.

For $U \in \{A, B, AB\}$, let $\bar{U}$ be the complement of $U$ in $AB$, and put $D_U = \sigma_U$ and $M_U = \Trsub{\bar{U}}{M}$. Because $\omega_{UE}(t) \ge 0$ has diagonal blocks $(1 - at)D_U$ and $at D_U$, its off-diagonal block $\sqrt{t} M_U$ automatically maps $\supp D_U$ into $\supp D_U$ and vanishes on $(\supp D_U)^\perp$. Define
\begin{equation}
Q_U = \Tr\qty(M_U^\dagger D_U^{-1} M_U), \qquad
C_U(t) = a D_U - (1 - at)^{-1} M_U^\dagger D_U^{-1} M_U.
\label{eq:sm_QU_CU}
\end{equation}
Setting $D = (1 - at)D_U$ on $\supp D_U$, block elimination gives the exact congruence factorization
\begin{equation}
\omega_{UE}(t) = R \begin{pmatrix} D & 0 \\ 0 & t C_U(t) \end{pmatrix} R^\dagger, \qquad
R = \begin{pmatrix} I & 0 \\ \sqrt{t}\,M_U^\dagger D^{-1} & I \end{pmatrix},
\label{eq:sm_diag_block}
\end{equation}
with $C_U(t) \ge 0$ by positivity of $\omega_{UE}(t)$. Call the middle block-diagonal matrix $H$. Because $RHR^\dagger$ and $H^{1/2}R^\dagger R H^{1/2}$ share the same spectrum and $R^\dagger R = I + O(\sqrt{t})$, Weyl's min-max principle implies that every ordered eigenvalue of $\omega_{UE}(t)$ equals the corresponding eigenvalue of $H$ multiplied by $1 + O(\sqrt{t})$. The small eigenvalues are therefore $t\lambda_j(C_U(0)) + O(t^{3/2})$ (and $O(t^2)$ whenever $\lambda_j(C_U(0)) = 0$). For the large eigenvalues, Cauchy's interlacing theorem applied to the top-left block $D$ shows that the first $\rank D_U$ eigenvalues in decreasing order obey $\mu_j \ge \lambda_j(D) = (1 - at)\lambda_j(D_U)$. Because their total excess satisfies
\begin{equation}
\sum_{j=1}^{\rank D_U} \qty[\mu_j - \lambda_j(D)] \le \Tr\omega_{UE}(t) - \Tr D = at,
\label{eq:sm_interlace}
\end{equation}
every large eigenvalue equals $\lambda_j(D_U) + O(t)$.

Since $-x\log x$ is smooth at each positive eigenvalue $\lambda_j(D_U)$, the large eigenvalues contribute $S(D_U) + O(t)$. Each zero eigenvalue of $C_U(0)$ shifts to $O(t^2)$ and contributes $O(t^2\log(1/t)) = O(t)$, whereas each positive eigenvalue $c = \lambda_j(C_U(0))$ contributes $c t\log(1/t) + O(t)$. Summing over all eigenvalues and using $\Tr C_U(0) = a - Q_U$ gives
\begin{equation}
S(UE)_{\omega(t)} = S(D_U) + t\log(1/t)\,(a - Q_U) + O(t).
\label{eq:sm_SUE}
\end{equation}
Because $\Tr M = 0$, the reduced state on $E$ has eigenvalues $1 - at$ and $at$, giving $S(E)_{\omega(t)} = h(at) = at\log(1/t) + O(t)$. Thus $I(U:E)_{\omega(t)} = Q_U\,t\log(1/t) + O(t)$, and substituting into $I(A:B|E) = I(A:B) + I(AB:E) - I(A:E) - I(B:E)$ yields
\begin{equation}
I(A:B|E)_{\omega(t)} = I(A:B)_\sigma - t\log(1/t)\,(Q_A + Q_B - Q_{AB}) + O(t).
\label{eq:sm_cmi_exp}
\end{equation}
Whenever $Q_A + Q_B > Q_{AB}$, sufficiently small $t > 0$ produces an extension strictly below $2m(\sigma)$.

To prove equivalence with Eq.~(12), equip the space of centered operators ($\av{K} = 0$) on $\mathcal{S}$ with inner product $\langle K, H \rangle_\sigma = \Tr(\sigma K^\dagger H)$ and norm $\norm{K}_\sigma = \sqrt{\langle K, K \rangle_\sigma}$, and equip the centered operator spaces on $\supp\sigma_A$ and $\supp\sigma_B$ similarly. Define a linear map $\Phi_\sigma$ into the direct sum of the two local centered spaces (with squared norm $\norm{K_A}_{\sigma_A}^2 + \norm{K_B}_{\sigma_B}^2$) by
\begin{equation}
\Phi_\sigma(K) = (K_A, K_B), \qquad
K_U = \Trsub{\bar{U}}{K\sigma}\,\sigma_U^{-1} \quad (U \in \{A, B\}),
\label{eq:sm_localmap}
\end{equation}
extending $K$ by zero on $\mathcal{S}^\perp$. Every traceless supported $M$ corresponds uniquely to a centered $K$ via $M^\dagger = K\sigma$, with $Q_{AB} = \norm{K}_\sigma^2$ and $Q_U = \norm{K_U}_{\sigma_U}^2$. Hence $Q_A + Q_B > Q_{AB}$ holds for some $M$ if and only if $\norm{\Phi_\sigma} > 1$.

For any pair of centered local operators $O = (O_A, O_B)$, put $L = O_A \otimes I_B + I_A \otimes O_B$. Since $K_A^\dagger = \sigma_A^{-1}\Trsub{B}{\sigma K^\dagger}$ gives $\Tr(\sigma_A K_A^\dagger O_A) = \Tr[\sigma K^\dagger(O_A \otimes I_B)]$ and symmetrically on $B$, we obtain
\begin{equation}
\langle \Phi_\sigma(K), O \rangle = \Tr(\sigma K^\dagger L) = \langle K, PLP \rangle_\sigma,
\label{eq:sm_adj}
\end{equation}
where $PLP$ is centered because $\av{PLP} = \av{L} = 0$. The adjoint is therefore $\Phi_\sigma^*(O) = PLP$. Since $\norm{\Phi_\sigma} = \norm{\Phi_\sigma^*}$, a positive leading gain in Eq.~\eqref{eq:sm_cmi_exp} exists if and only if some centered pair $O$ obeys $\norm{PLP}_\sigma^2 > \norm{O_A}_{\sigma_A}^2 + \norm{O_B}_{\sigma_B}^2$. Decomposing $L\sqrt{\sigma}$ orthogonally along $P$ and $I_{AB} - P$ gives
\begin{align}
\norm{PLP}_\sigma^2 &= \norm{PL\sqrt{\sigma}}_2^2
= \norm{L\sqrt{\sigma}}_2^2 - \norm{(I_{AB} - P)L\sqrt{\sigma}}_2^2 \nonumber \\
&= \norm{O_A}_{\sigma_A}^2 + \norm{O_B}_{\sigma_B}^2 + 2\Re\av{O_A^\dagger \otimes O_B} - \norm{(I_{AB} - P)L\sqrt{\sigma}}_2^2,
\label{eq:sm_test_proof}
\end{align}
so $\norm{PLP}_\sigma^2 - \norm{O_A}_{\sigma_A}^2 - \norm{O_B}_{\sigma_B}^2 > 0$ is equivalent to Eq.~(12). Given any pair satisfying Eq.~(12), an explicit improving choice is $K = PLP$ (hence $M = \sigma L^\dagger P$), because Cauchy-Schwarz gives
\begin{equation}
\norm{\Phi_\sigma(K)}\norm{O} \ge \abs{\langle \Phi_\sigma(K), O \rangle} = \norm{K}_\sigma^2.
\label{eq:sm_explicit_K}
\end{equation}
Since $\norm{K}_\sigma > \norm{O}$, dividing by $\norm{O}$ yields $\norm{\Phi_\sigma(K)} > \norm{K}_\sigma$, so $Q_A + Q_B > Q_{AB}$. Failure of Eq.~(12) rules out only a positive leading coefficient in Eq.~\eqref{eq:sm_cmi_exp} and does not exclude higher-order perturbations or larger memories.

For numerical evaluation at $\rank\sigma > 1$, pick a complex basis $\{M_j\}$ of traceless operators on $\mathcal{S}$. The maximal normalized leading gain $(Q_A + Q_B - Q_{AB})/Q_{AB}$ equals the generalized eigenvalue
\begin{equation}
\Lambda(\sigma) = \lambda_{\max}\qty[G_{AB}^{-1/2}(G_A + G_B)G_{AB}^{-1/2}] - 1, \qquad
(G_U)_{ij} = \Tr\qty[(M_i)_U^\dagger D_U^{-1} (M_j)_U],
\label{eq:sm_geneig}
\end{equation}
where $G_{AB} > 0$. By Eq.~\eqref{eq:sm_localmap}, the cross term $\Tr[\sigma K^\dagger(K_A \otimes I_B)]$ equals $\Tr(\sigma_A K_A^\dagger K_A) = Q_A$, so expanding the Hilbert-Schmidt norm gives
\begin{equation}
Q_{AB} - Q_A = \norm{\qty[K - (K_A \otimes I_B)]\sqrt{\sigma}}_2^2 \ge 0,
\label{eq:sm_saturation}
\end{equation}
and symmetrically $Q_{AB} - Q_B \ge 0$, proving $\Lambda(\sigma) \le 1$. Equality holds for some nonzero centered $K$ if and only if both squares vanish, meaning two local operators induce the same nonscalar action preserving $\mathcal{S}$,
\begin{equation}
(A_0 \otimes I_B)\big|_{\mathcal{S}} = (I_A \otimes B_0)\big|_{\mathcal{S}} = K_0\colon \mathcal{S} \to \mathcal{S}.
\label{eq:sm_common_action}
\end{equation}
Centering $A_0$, $B_0$, and $K_0$ by $\Tr(\sigma K_0)$ produces an admissible nonzero $K$ saturating $\Lambda(\sigma) = 1$, and conversely vanishing of both squares identifies such a common action.

\subsection{Support Classes and Higher-Dimensional Separation}

We now verify every support class yielding strict separation via Eq.~\eqref{eq:sm_test_proof}.

\textit{1. Full marginal product ($\Delta(\sigma) = 0$).} Here $P = I_{AB}$ and the leakage term vanishes. For any nonproduct $\sigma$, expanding $\sigma - \sigma_A \otimes \sigma_B$ in a tensor-product basis of Hermitian local observables supplies a correlated pair. Centering and flipping one sign if needed satisfies Eq.~(12).

\textit{2. One missing direction ($\Delta(\sigma) = 1$).} Here $\mathcal{S} = \ket{w}^\perp$ inside $\mathcal{T}$ for a unit vector written in its Schmidt bases as $\ket{w} = \sum_{i=1}^r s_i \ket{ii}$ ($s_i > 0$). For $1 \le i, j \le r$, define uncentered local shift operators
\begin{equation}
A_{ij} = s_i \ketbra{j}{i}, \qquad B_{ij} = -s_j \ketbra{i}{j}.
\label{eq:sm_corank1_ops}
\end{equation}
Acting on the missing bra $\bra{w}$ gives $\bra{w}(A_{ij} \otimes I_B) = s_i s_j \bra{ij}$ and $\bra{w}(I_A \otimes B_{ij}) = -s_i s_j \bra{ij}$, so $\bra{w}(A_{ij} \otimes I_B + I_A \otimes B_{ij}) = 0$. Hence $(I_{AB} - P)(A_{ij} \otimes I_B + I_A \otimes B_{ij})P = 0$, and subtracting scalar means preserves $\mathcal{S}$ with zero leakage. Writing centered operators with tildes, noting $\av{\tilde{A}^\dagger \otimes \tilde{B}} = \Tr[(\sigma - \sigma_A \otimes \sigma_B)(A^\dagger \otimes B)]$, and using $\sum_{i,j} A_{ij}^\dagger \otimes B_{ij} = -\ketbra{w}{w}$ with $\sigma\ket{w} = 0$ yields
\begin{equation}
\sum_{i,j=1}^r \av{\tilde{A}_{ij}^\dagger \otimes \tilde{B}_{ij}}
= \Tr\qty[(\sigma - \sigma_A \otimes \sigma_B)(-\ketbra{w}{w})]
= \bra{w}\sigma_A \otimes \sigma_B\ket{w} > 0.
\label{eq:sm_corank1_cov}
\end{equation}
Because $\sigma_A$ and $\sigma_B$ are positive definite on their supports, some pair $(i, j)$ has strictly positive real covariance and passes Eq.~(12).

\textit{3. Two-dimensional two-qubit support with full marginal ranks.} Any two-dimensional subspace $\mathcal{S} \subset \mathbb{C}^2 \otimes \mathbb{C}^2$ contains a product vector because the $2 \times 2$ determinant of $\alpha_1\ket{\psi_1} + \alpha_2\ket{\psi_2}$ is a homogeneous quadratic over $\mathbb{C}$, which either vanishes identically or has a projective root. Mapping this product vector to $\ket{00}$ by local unitaries and orthogonalizing a second basis vector against $\ket{00}$ yields
\begin{equation}
\mathcal{S} = \operatorname{span}\{\ket{00}, \ket{v}\}, \qquad
\ket{v} = b\ket{01} + c\ket{10} + f\ket{11}.
\label{eq:sm_rank2_sub}
\end{equation}
Define the local operators
\begin{equation}
A_0 = (b\ket{0} + f\ket{1})\bra{1}, \qquad B_0 = (c\ket{0} + f\ket{1})\bra{1}.
\label{eq:sm_rank2_ops}
\end{equation}
Both annihilate $\ket{00}$ on their respective sites, while
\begin{equation}
(A_0 \otimes I_B)\ket{v} = (I_A \otimes B_0)\ket{v}
= (b\ket{0} + f\ket{1}) \otimes (c\ket{0} + f\ket{1}) = bc\ket{00} + f\ket{v}.
\label{eq:sm_rank2_act}
\end{equation}
This common action is scalar only when $f = bc = 0$. However, $f = b = 0$ leaves $\mathcal{S} = \operatorname{span}\{\ket{00}, \ket{10}\}$ ($\rank\sigma_B = 1$), and $f = c = 0$ leaves $\mathcal{S} = \operatorname{span}\{\ket{00}, \ket{01}\}$ ($\rank\sigma_A = 1$). Full marginal ranks therefore guarantee a nonscalar common action (including the nilpotent case $f = 0, bc \neq 0$), satisfying Eq.~\eqref{eq:sm_common_action} with $\Lambda(\sigma) = 1$.

For any entangled $\rho$ with $\Delta(\rho) \le 1$, Eq.~\eqref{eq:sm_corank_proof} places every entangled optimal component $\sigma$ into case 1 or 2. For any mixed entangled two-qubit $\rho$, every entangled component has full marginal ranks, so Eq.~\eqref{eq:sm_contact} forces $\mathcal{S} = \mathcal{R}$ (rank two, three, or four), covered by cases 1 through 3. Every such component is mixed and admits an improving weak-qubit extension, completing Theorem~2 (Eqs.~(9) and (10)) via Eqs.~\eqref{eq:sm_transfer} and \eqref{eq:sm_ef_delta2}.

\textit{4. Corank-two kernels inside a $2 \times 2$ product subspace.} Suppose $\rho$ is entangled with $\Delta(\rho) = 2$ and its kernel $\mathcal{V} \ominus \mathcal{R}$ lies inside a single $2 \times 2$ product subspace (for instance, spanned by two product vectors). By Eq.~\eqref{eq:sm_contact}, the kernel of an entangled optimal component $\sigma$ inside $\mathcal{T}$ is the orthogonal projection of $\mathcal{V} \ominus \mathcal{R}$ onto $\mathcal{T}$, which again lies in a $2 \times 2$ product subspace (enlarging either local factor to dimension two if needed). If the kernel dimension drops below two, cases 1 or 2 apply. Otherwise let $R_A$ and $R_B$ be the rank-two projectors onto those local factors, put $R = R_A \otimes R_B$, and suppose for contradiction that no pair passes Eq.~(12). Because the kernel $\mathcal{T} \ominus \mathcal{S}$ lies inside $\operatorname{ran} R$, we have $I_{AB} - P \le R$ on $\mathcal{T}$, so $(I_{AB} - P)R = I_{AB} - P$ and $RP = PR$. For any $A_0$ obeying $A_0 = (I_A - R_A)A_0$, we obtain $(I_{AB} - P)(A_0 \otimes I_B) = (I_{AB} - P)R(A_0 \otimes I_B) = 0$, so its centered version preserves $\mathcal{S}$. Pairing it with the centered version of $z B_0$ for any $B_0$ on $\supp\sigma_B$ and complex $z$ gives leakage penalty $O(\abs{z}^2)$ and covariance $2\Re[z{\rm Tr}(H(A_0^\dagger \otimes B_0))]$, where $H = \sigma - \sigma_A \otimes \sigma_B$. Varying the phase of $z$ at small $\abs{z}$ forces ${\rm Tr}[H(A_0^\dagger \otimes B_0)] = 0$ for all such $A_0, B_0$. Hence $((I_A - R_A) \otimes I_B)H = 0$, and by Hermiticity and symmetry, $H = RHR$. Setting $u_A = \Tr(R_A \sigma_A) > 0$ and $u_B = \Tr(R_B \sigma_B) > 0$, vanishing partial traces of $H = RHR$ yield $\Tr(R\sigma R) = u_A u_B$ and a normalized two-qubit state on $\operatorname{ran} R$,
\begin{equation}
\tau = \frac{R\sigma R}{u_A u_B} = \tau_A \otimes \tau_B + \frac{H}{u_A u_B}, \qquad
\tau_A = \frac{R_A \sigma_A R_A}{u_A}, \qquad
\tau_B = \frac{R_B \sigma_B R_B}{u_B}.
\label{eq:sm_corank2_comp}
\end{equation}
Because the two-dimensional kernel lies in $\operatorname{ran} R$ while $\sigma_A, \sigma_B$ are positive definite on their supports, $\tau$ has rank two (support $\mathcal{S} \cap \operatorname{ran} R = \operatorname{ran}(RP)$) and full marginal ranks. Case 3 supplies centered operators $(O_A, O_B)$ on $\operatorname{ran} R_A, \operatorname{ran} R_B$ preserving $\supp\tau$ with positive real covariance. Extending both by zero on each local complement gives $L_R = O_A \otimes I_B + I_A \otimes O_B$, which vanishes on $(I_{AB} - R)$ and maps $\operatorname{ran}(RP)$ into itself, so $(I_{AB} - P)L_R P = (I_{AB} - P)L_R(RP) = 0$. Centering on $\sigma$ is preserved and the covariance scales by $u_A u_B > 0$, contradicting the assumption. Equations~\eqref{eq:sm_transfer} and \eqref{eq:sm_ef_delta2} then prove Eq.~(10).

\textit{5. Matched direct sums of locally independent subspaces.} Suppose the exact support of an entangled state $\rho$ decomposes as
\begin{equation}
\mathcal{R} = \bigoplus_{i=1}^m \mathcal{R}_i, \qquad \mathcal{R}_i \subseteq \mathcal{U}_i \otimes \mathcal{V}_i,
\label{eq:sm_matched_blocks}
\end{equation}
where $\{\mathcal{U}_i\}$ form a direct sum on $A$ and $\{\mathcal{V}_i\}$ form a direct sum on $B$ (orthogonality is unnecessary), with $\mathcal{U}_i, \mathcal{V}_i$ the marginal supports of $\mathcal{R}_i$. Assume each block satisfies either $\dim\mathcal{U}_i \dim\mathcal{V}_i - \dim\mathcal{R}_i \le 1$ or $\dim\mathcal{U}_i = \dim\mathcal{V}_i = \dim\mathcal{R}_i = 2$. Take any entangled optimal component $\sigma$. Because $\supp\sigma_A$ is spanned by partial contractions $(I_A \otimes \bra{\phi})\ket{\psi}$ ($\ket{\psi} \in \mathcal{S}$) and linear independence of $\{\mathcal{V}_i\}$ supplies dual functionals isolating each $\mathcal{V}_i$ while annihilating all $\mathcal{V}_j$ ($j \neq i$), we obtain $\supp\sigma_A = \bigoplus_i \mathcal{U}_i'$ and $\supp\sigma_B = \bigoplus_i \mathcal{V}_i'$ with $\mathcal{U}_i' \subseteq \mathcal{U}_i$ and $\mathcal{V}_i' \subseteq \mathcal{V}_i$. Intersecting via Eq.~\eqref{eq:sm_contact} yields
\begin{equation}
\mathcal{S} = \bigoplus_{i=1}^m \qty[\mathcal{R}_i \cap (\mathcal{U}_i' \otimes \mathcal{V}_i')].
\label{eq:sm_block_comp}
\end{equation}
If two or more blocks are occupied, local operators acting as distinct real scalars $c_i$ on each paired $\mathcal{U}_i', \mathcal{V}_i'$ satisfy Eq.~\eqref{eq:sm_common_action}. If only one block is occupied, cases 1 through 3 apply directly inside that block. Every entangled component is mixed and improvable, proving Eq.~(10). Requiring equality in Eq.~\eqref{eq:sm_matched_blocks} rather than mere inclusion is essential, because a pure Bell state inside $\operatorname{span}\{\ket{00}, \ket{11}\}$ obeys $\Ecemi = \Esq$.

\subsection{Finite-Sample Certification for Two Qubits}
\label{subsec:sm_witness}

For two qubits, separability is equivalent to $\rho^{T_B} \ge 0$~\cite{Peres1996,HHH1996} and entanglement is equivalent to $\det(\rho^{T_B}) < 0$~\cite{Augusiak2008}. Writing $p_j = \Tr[(\rho^{T_B})^j]$, Newton's identities for a $4 \times 4$ unit-trace matrix give
\begin{equation}
p_2 = \Tr(\rho^2), \qquad
24\det(\rho^{T_B}) = 1 - 6p_2 + 3p_2^2 + 8p_3 - 6p_4.
\label{eq:sm_pt_det}
\end{equation}
These moments can be estimated via copy permutations~\cite{Ekert2002,Augusiak2008} or randomized measurements~\cite{Elben2020}, using a joint confidence region to handle $p_2^2$ and certify both $p_2 < 1$ and $\det(\rho^{T_B}) < 0$.

A sufficient finite-sample test uses only one- and two-copy measurements on independent, identically prepared copies. Fix a unit vector $\ket{v}$ in advance from statistically independent pilot data, and measure $W_v = (\ketbra{v}{v})^{T_B}$ (outcomes in $[-1, 1]$ since $\norm{W_v}_\infty \le \norm{W_v}_2 = 1$) on $n$ fresh copies, obtaining sample mean $\widehat{w}$. On $N$ disjoint pairs of additional copies, measure the two-copy swap operator (equivalently the product of local swaps)~\cite{Ekert2002,Bovino2005}, whose $-1$ outcome occurs with probability $(1 - \Tr\rho^2)/2$ and is impossible for identical pure inputs. At significance level $\alpha \in (0, 1)$, we certify $\gamma(\rho) > 0$ (and hence strict catalytic loss in Corollary~1) whenever
\begin{equation}
\widehat{w} + \sqrt{\frac{2\ln(1/\alpha)}{n}} < 0
\qquad \text{and at least one swap outcome equals } -1.
\label{eq:sm_witness_test}
\end{equation}
For any separable state $\Tr(W_v \rho) \ge 0$, so Hoeffding's inequality~\cite{Hoeffding1963} bounds the false-positive probability by $\alpha$, whereas for any pure state the false-positive probability vanishes under ideal measurements. If bounded measurement biases $b_W, b_S$ affect outcomes in $[-1, 1]$, requiring $\widehat{w} + b_W + \sqrt{2\ln(2/\alpha)/n} < 0$ and sample swap mean $\widehat{s} + b_S + \sqrt{2\ln(2/\alpha)/N} < 1$ keeps the overall false-positive rate at most $\alpha$ by a union bound.

For states near a dephased Bell pair, an alternative witness uses only two local Pauli settings and avoids estimating a partial-transpose eigenvector. Define
\begin{equation}
W = \frac{1}{2}(\sigma_x \otimes \sigma_x + \sigma_z \otimes \sigma_z).
\label{eq:sm_pauli_w}
\end{equation}
On any product state with Bloch vectors $\mathbf{a}, \mathbf{b}$, Cauchy-Schwarz gives $\langle W \rangle = \frac{1}{2}(a_x b_x + a_z b_z) \le \frac{1}{2}$, so convexity yields $\langle W \rangle \le 1/2$ for all separable states. Measuring $\sigma_x \otimes \sigma_x$ or $\sigma_z \otimes \sigma_z$ uniformly at random on each of $n$ copies produces outcomes $Y_k \in \{-1, 1\}$ with mean $\langle W \rangle$, certifying entanglement at significance $\alpha$ whenever $\widehat{Y} - \sqrt{2\ln(1/\alpha)/n} > 1/2$. On $\rho_q$ (Sec.~\ref{sec:sm_examples}), $\langle W \rangle = (1 + q)/2$ exceeds $1/2$ by $q/2$, while the negative-swap probability is $p_-^{\mathrm{swap}} = (1 - q^2)/4$. Requiring the witness and swap tests to miss detection with probabilities at most $\beta_1$ and $\beta_2$ is guaranteed conservatively by Hoeffding's inequality whenever
\begin{equation}
n \ge \frac{2\bigl(\sqrt{\ln(1/\alpha)} + \sqrt{\ln(1/\beta_1)}\bigr)^2}{(q/2)^2}, \qquad
\bigl(1 - p_-^{\mathrm{swap}}\bigr)^N \le \beta_2.
\label{eq:sm_pauli_samples}
\end{equation}
At $q = 0.865$, $\alpha = 0.05$, and $\beta_1 = \beta_2 = 0.025$, Eq.~\eqref{eq:sm_pauli_samples} is satisfied by $n = 143$ Pauli measurements and $N = 57$ swap pairs ($257$ copies in total), giving at least $95\%$ overall detection probability under ideal independent preparations. These protocols certify the strict sign $\gamma(\rho) > 0$ rather than a bit-valued lower bound.

\section{Simultaneous Recovery, Divergence, and Sharing Range}
\label{sec:sm_tree}

This section supplies all derivations behind Lemma~1 (Eq.~(14)), Theorem~3 (Eqs.~(15) and (16)), Corollary~2 (Eq.~(17)), and Appendix~C (Eqs.~(C1) and (C2)). We first compute the classical cost $C_d$ and the multiparticle antisymmetric upper bound $U_d$. Next we describe the simultaneous binary-tree recovery channel, give an elementary trace-distance bound that already proves qualitative unbounded separation, and establish the sharp fidelity-exponent bound in Lemma~1 via common-rotation complex interpolation. We then combine Lemma~1 with Werner shareability to prove Theorem~3, derive a noise-robustness bound for near-antisymmetric states, and verify all-pairs distillation. Finally, we prove the strengthened Corollary~2, the monogamy-deficit relation, pure tripartite monogamy, and the fixed-dimension quantitative monogamy bound.

\subsection{Classical Cost and Multiparticle Antisymmetric Bound}

Let $d \ge 2$, $P_- = (I_{AB} - \Fswap)/2$, and $\alpha_d = P_- / \binom{d}{2}$. Every positive-weight component $\sigma$ in a convex decomposition of $\alpha_d$ lies in $\operatorname{ran}(P_-)$, so $\Tr(P_- \sigma) = 1$ and $\Fswap \sigma \Fswap = \sigma$, forcing equal marginals $\sigma_A = \sigma_B = \nu$. Measuring $\{P_-, I_{AB} - P_-\}$ accepts $\sigma$ with probability $1$, whereas on $\nu \otimes \nu$ the swap identity $\Tr[\Fswap(U \otimes V)] = \Tr(UV)$ and $\Tr(\nu^2) \ge 1/d$ yield
\begin{equation}
p_- = \Tr\qty[P_-(\nu \otimes \nu)] = \frac{1 - \Tr(\nu^2)}{2} \le \frac{d-1}{2d}.
\label{eq:sm_anti_prob}
\end{equation}
Monotonicity of relative entropy under measurements~\cite{Lindblad1975,Carlen2016} gives
\begin{equation}
I(A:B)_\sigma = \Drel(\sigma \Vert \nu \otimes \nu) \ge -\log p_- \ge \log\frac{2d}{d-1}.
\label{eq:sm_anti_mi}
\end{equation}
Since $\alpha_d$ has uniform marginals $I/d$ and entropy $\log\binom{d}{2}$, the trivial ensemble attains $m(\alpha_d) = \frac{1}{2}\log[2d/(d-1)]$, giving $C_d = \Esqcl(\alpha_d) = \frac{1}{2}\log[2d/(d-1)]$~\cite{Carlen2016,Bauml2015}.

For the quantum upper bound~\cite{Christandl2012}, let $\omega^{(m)}$ be the normalized projector onto the $m$-particle antisymmetric subspace $\bigwedge^m \mathbb{C}^d \subset (\mathbb{C}^d)^{\otimes m}$ ($2 \le m \le d$), assigning two particles to $AB$ and the remaining $m - 2$ particles to $E$. Every $j$-particle marginal is invariant under $U^{\otimes j}$ for all unitaries $U$ on $\mathbb{C}^d$. Because $\bigwedge^j \mathbb{C}^d$ is an irreducible representation of the unitary group, Schur's lemma forces every $j$-particle marginal to be maximally mixed on $\bigwedge^j \mathbb{C}^d$ with entropy $S_j = \log\binom{d}{j}$. Evaluating $I(A:B|E)_{\omega^{(m)}} = 2S_{m-1} - S_m - S_{m-2}$ gives
\begin{equation}
2\Esq(\alpha_d) \le \log\frac{\binom{d}{m-1}^2}{\binom{d}{m}\binom{d}{m-2}}
= \log\frac{m(d - m + 2)}{(m-1)(d - m + 1)}.
\label{eq:sm_ext_binom}
\end{equation}
Choosing $m$ nearest $(d + 2)/2$ minimizes this ratio and proves Eq.~(C1),
\begin{equation}
\Esq(\alpha_d) \le U_d = \begin{cases}
\log\dfrac{d + 2}{d}, & d \text{ even}, \\[8pt]
\dfrac{1}{2}\log\dfrac{d + 3}{d - 1}, & d \text{ odd},
\end{cases}
\label{eq:sm_Ud}
\end{equation}
which obeys $dU_d \to 2/\ln 2$ as $d \to \infty$. A recent preprint~\cite{Wilde2026Anti} establishes equality $\Esq(\alpha_d) = U_d$ for even $d$; all proofs below rely solely on the upper bound in Eq.~\eqref{eq:sm_Ud}.

\subsection{Binary-Tree Recovery and Elementary Separation Bound}

For any state $\omega_{ABXY}$, put $E = XY$, $r = \omega_{AE}$, $\tau = \omega_{AEB}$, and
\begin{align}
a_X &= I(A:Y|X)_\omega, &
a_Y &= I(A:X|Y)_\omega, \nonumber \\
b &= I(A:B|E)_\omega, &
L_\ell &= \frac{\ell}{2}(a_X + a_Y) + b.
\label{eq:sm_tree_cost}
\end{align}
System $A$ serves as the reference in both $a_X$ and $a_Y$; for general states $a_Y$ differs from $\delta_Y = I(B:X|Y)_\omega$, coinciding under swap symmetry. At each internal node of a depth-$\ell$ binary tree, we apply a recovery channel $\mathcal{R}_X\colon X \to XY$ and a recovery channel $\mathcal{R}_Y\colon Y \to XY$ simultaneously on the disjoint inputs $X$ and $Y$. At each of the $2^\ell$ leaves, we apply a terminal channel $\mathcal{W}\colon E \to EB$. System $A$ is never acted upon. Because sibling channels are trace preserving, tracing out all other branches commutes backward through the tree, so the average leaf marginal on $AEB$ equals
\begin{equation}
\bar{\tau} = (\mathcal{W} \circ \mathcal{M}^\ell)(r), \qquad
\mathcal{M}(G) = \frac{1}{2}\qty[\mathcal{R}_X(\Trsub{Y}{G}) + \mathcal{R}_Y(\Trsub{X}{G})],
\label{eq:sm_Mt}
\end{equation}
with $\id_A$ implicit. Tracing out all leaf $E$ registers and uniformly permuting the $2^\ell$ copies of $B$ produces a $2^\ell$-extendible marginal $\bar{\tau}_{AB}$.

Before proving Lemma~1, we note that an elementary trace-distance estimate already establishes qualitative unbounded separation. Single-step recovery~\cite{Fawzi2015,Junge2018} on each branch gives trace distance at most $\sqrt{1 - 2^{-a}} \le \sqrt{a\ln 2}$, so convexity of trace distance and concavity of the square root give $T(r, \mathcal{M}(r)) \le \sqrt{(a_X + a_Y)\ln 2 / 2}$. Contractivity of $\mathcal{M}$ and $\mathcal{W}$ together with the triangle inequality across $\ell$ internal levels plus the terminal step yield
\begin{equation}
T(\tau, \bar{\tau}) \le \sqrt{\ln 2}\qty(\ell\sqrt{\frac{a_X + a_Y}{2}} + \sqrt{b}).
\label{eq:sm_short_tree}
\end{equation}
On $\alpha_d$, swap invariance gives $a_X + a_Y = 2(c_\omega - s_\omega)$ and $b = 2s_\omega$, so $T(\alpha_d, \bar{\tau}_{AB}) \le \sqrt{\ln 2}(\ell + \sqrt{2})\sqrt{c_\omega}$. Choosing $\ell = \lceil\log(2d)\rceil$ gives $2^\ell \ge 2d$, so Eq.~\eqref{eq:sm_share_test} below bounds $\Tr(P_- \bar{\tau}_{AB}) \le q_{d,\ell} < 3/4$ and forces $T(\alpha_d, \bar{\tau}_{AB}) > 1/4$. This already proves $\Ecemi(\alpha_d) \ge [16(\ln 2)(\ell + \sqrt{2})^2]^{-1} = \Omega((\log d)^{-2})$ and $\Ecemi(\alpha_d)/\Esq(\alpha_d) = \Omega(d/(\log d)^2)$. To sharpen this lower bound to $(1 - o(1))/\log d$ and obtain tight finite-dimensional certificates, we next add all losses directly in the fidelity exponent.

\subsection{Complex Interpolation and Proof of Lemma~1}

Consider first a single recovery step on a strictly positive target state $\xi_{AKD}$, keeping $K$ and recovering $D$. Set
\begin{equation}
\sigma_{AK} = \xi_{AK}, \qquad
\Gamma_0 = I_A \otimes \xi_K, \qquad
\Gamma_1 = I_A \otimes \xi_{KD}.
\label{eq:sm_tree_ops}
\end{equation}
Equip the matrix spaces with $\langle G, H \rangle = \Tr(G^\dagger H)$. On the closed strip $0 \le \Re z \le 1$, define the bounded analytic linear map $V_z$ from matrices on $AK$ to matrices on $AKD$ via spectral calculus by
\begin{equation}
V_z(H) = \Gamma_1^{z/2} \qty[\qty(\Gamma_0^{-z/2} H \sigma_{AK}^{(z-1)/2}) \otimes I_D] \xi^{(1-z)/2}.
\label{eq:sm_Vz}
\end{equation}
On the left boundary $\Re z = 0$, $V_0(H) = [(H\sigma_{AK}^{-1/2}) \otimes I_D]\sqrt{\xi}$ obeys $\norm{V_0(H)}_2 = \norm{H}_2$ (from $\Trsub{D}{\xi} = \sigma_{AK}$), and multiplying by unitary imaginary powers shows that $V_{it}$ is an isometry for all real $t$. Direct evaluation gives
\begin{equation}
V_0(\sqrt{\sigma_{AK}}) = \sqrt{\xi}, \qquad
V_0^*(Z) = \Trsub{D}{Z\sqrt{\xi}}\,\sigma_{AK}^{-1/2}, \qquad
V_0^*(\sqrt{\xi}) = \sqrt{\sigma_{AK}}.
\label{eq:sm_V0_adj}
\end{equation}
For any matrix $Z$ on $AKD$, taking the partial trace over $D$ of the positive block matrix $\mqty(Z \\ \sqrt{\xi})\mqty(Z^\dagger & \sqrt{\xi})$ preserves positivity and yields
\begin{equation}
\begin{pmatrix} \Trsub{D}{ZZ^\dagger} & \Trsub{D}{Z\sqrt{\xi}} \\ \Trsub{D}{\sqrt{\xi} Z^\dagger} & \sigma_{AK} \end{pmatrix} \ge 0.
\label{eq:sm_schur_block}
\end{equation}
Because $\sigma_{AK} > 0$, nonnegativity of its Schur complement proves the matrix-order inequality
\begin{equation}
V_0^*(Z)V_0^*(Z)^\dagger \le \Trsub{D}{ZZ^\dagger}.
\label{eq:sm_V0_dom}
\end{equation}

On the right boundary $z = 1 + it$ ($t \in \mathbb{R}$), put $q_t = (1 + it)/2$. The rightmost unitary powers $\sigma_{AK}^{it/2}$ and $\xi^{-it/2}$ cancel in the outer product, yielding the rotated Petz recovery channel~\cite{WildeRecovery,Junge2018,Sutter2017}
\begin{align}
V_{1+it}(H)V_{1+it}(H)^\dagger &= \mathcal{R}_t(HH^\dagger), \nonumber \\
\mathcal{R}_t(G) &= \Gamma_1^{q_t}\qty[\qty(\Gamma_0^{-q_t} G \Gamma_0^{-\bar{q}_t}) \otimes I_D]\Gamma_1^{\bar{q}_t}.
\label{eq:sm_petz}
\end{align}
Since $q_t + \bar{q}_t = 1$ and $\Trsub{D}{\Gamma_1} = \Gamma_0$, $\mathcal{R}_t$ is CPTP and acts trivially on $A$. Putting $H = \sqrt{\sigma_{AK}}$ simplifies Eq.~\eqref{eq:sm_Vz} to
\begin{equation}
V_z(\sqrt{\sigma_{AK}}) = \Gamma_1^{z/2} \qty[\qty(\Gamma_0^{-z/2} \sigma_{AK}^{z/2}) \otimes I_D] \xi^{(1-z)/2}.
\label{eq:sm_Vz_root}
\end{equation}
Differentiating Eq.~\eqref{eq:sm_Vz_root} at $z = 0$ and taking the inner product with $\sqrt{\xi}$ gives
\begin{align}
\langle \sqrt{\xi}, V_0'(\sqrt{\sigma_{AK}}) \rangle
&= \frac{1}{2}\qty{\Tr\qty[\xi(\ln\Gamma_1 - \ln\xi)] + \Tr\qty[\sigma_{AK}(\ln\sigma_{AK} - \ln\Gamma_0)]} \nonumber \\
&= \frac{\ln 2}{2}\qty[S(AKD)_\xi - S(KD)_\xi - S(AK)_\xi + S(K)_\xi]
= -\frac{\ln 2}{2}\,I(A:D|K)_\xi,
\label{eq:sm_deriv}
\end{align}
where $\ln 2$ converts bits into the natural-logarithm units produced by differentiation.

Assume now that $\tau = \omega_{AEB}$ is strictly positive. Build $V_{X,z}$ and $V_{Y,z}$ via Eq.~\eqref{eq:sm_Vz} for target $r = \omega_{AE}$ (keeping $X$ or $Y$, with outputs ordered as $AXY$), build $W_z$ for target $\tau$ (keeping $E$ and recovering $B$), and define
\begin{equation}
T_{j,z} = V_{j,z}V_{j,0}^* \quad (j \in \{X, Y\}), \qquad
T_z = \frac{1}{2}(T_{X,z} + T_{Y,z}), \qquad
f(z) = \langle \sqrt{\tau},\, W_z T_z^\ell(\sqrt{r}) \rangle.
\label{eq:sm_fz}
\end{equation}
At $z = 0$, each $T_{j,0}$ is a self-adjoint orthogonal projection fixing $\sqrt{r}$, so $T_0(\sqrt{r}) = T_0^*(\sqrt{r}) = \sqrt{r}$, $W_0^*(\sqrt{\tau}) = \sqrt{r}$, and $f(0) = 1$. On the left boundary $z = it$, each $T_{j,it}$ is a contraction and $W_{it}$ is an isometry, giving $\norm{T_{it}}_{2\to 2} \le 1$ and $\abs{f(it)} \le 1$. Differentiating $W_z T_z^\ell(\sqrt{r})$ at $z = 0$ by the product rule generates one derivative term on $W_0$ plus $\ell$ internal terms $\langle \sqrt{\tau}, W_0 T_0^s T_0' T_0^{\ell-1-s}(\sqrt{r})\rangle$ ($0 \le s < \ell$). Because $T_0$ fixes $\sqrt{r}$ while $(W_0 T_0^s)^*(\sqrt{\tau}) = \sqrt{r}$, all $\ell$ internal terms equal $\langle \sqrt{r}, T_0'(\sqrt{r}) \rangle$, and Eq.~\eqref{eq:sm_deriv} yields
\begin{equation}
f'(0) = \langle \sqrt{\tau}, W_0'(\sqrt{r}) \rangle + \frac{\ell}{2}\sum_{j \in \{X, Y\}} \langle \sqrt{r}, V_{j,0}'V_{j,0}^*(\sqrt{r}) \rangle = -\frac{\ln 2}{2}\,L_\ell.
\label{eq:sm_fprime}
\end{equation}

At $z = 1 + it$, build the physical tree of Eq.~\eqref{eq:sm_Mt} using the rotated Petz channels of Eq.~\eqref{eq:sm_petz} with this same rotation parameter $t$ at every node and leaf, writing $\mathcal{M}_t$, $\mathcal{W}_t$, and $\bar{\tau}_t$ for the resulting maps and mean leaf marginal. For any amplitude $Z$, put $U = T_{X,1+it}(Z)$ and $V = T_{Y,1+it}(Z)$. Positivity of $(U - V)(U - V)^\dagger$ implies $\frac{1}{4}(U + V)(U + V)^\dagger \le \frac{1}{2}(UU^\dagger + VV^\dagger)$, so Eqs.~\eqref{eq:sm_V0_dom} and \eqref{eq:sm_petz} with complete positivity of $\mathcal{R}_{X,t}, \mathcal{R}_{Y,t}$ yield
\begin{equation}
T_{1+it}(Z)T_{1+it}(Z)^\dagger \le \frac{1}{2}(UU^\dagger + VV^\dagger) \le \mathcal{M}_t(ZZ^\dagger).
\label{eq:sm_avg_step}
\end{equation}
Iterating by complete positivity of $\mathcal{M}_t$ and applying Eq.~\eqref{eq:sm_petz} to $W_{1+it}$ shows that the terminal amplitude $\bar{Z} = W_{1+it} T_{1+it}^\ell(\sqrt{r})$ obeys
\begin{equation}
\bar{Z}\bar{Z}^\dagger \le (\mathcal{W}_t \circ \mathcal{M}_t^\ell)(r) = \bar{\tau}_t.
\label{eq:sm_mean_dom}
\end{equation}
Conjugating by $\sqrt{\tau}$ and applying operator monotonicity of the square root (the L\"{o}wner-Heinz theorem) gives
\begin{equation}
\abs{f(1+it)} \le \norm{\sqrt{\tau}\,\bar{Z}}_1 = \Tr\sqrt{\sqrt{\tau}\,\bar{Z}\bar{Z}^\dagger\sqrt{\tau}}
\le \Tr\sqrt{\sqrt{\tau}\,\bar{\tau}_t\sqrt{\tau}} = F(\tau, \bar{\tau}_t).
\label{eq:sm_right_bound}
\end{equation}
Hadamard's three-lines theorem gives $\abs{f(u)} \le [\sup_t F(\tau, \bar{\tau}_t)]^u$ for $0 < u < 1$. Taking natural logarithms, dividing by $u$, and sending $u \downarrow 0$ yields $-\frac{\ln 2}{2}L_\ell = \Re f'(0) \le \ln\sup_t F(\tau, \bar{\tau}_t)$. Because fidelity cannot decrease under tracing out $E$,
\begin{equation}
\sup_{t \in \mathbb{R}} F\qty(\omega_{AB}, (\bar{\tau}_t)_{AB})^2 \ge 2^{-L_\ell}.
\label{eq:sm_fid_sup}
\end{equation}
For an arbitrary (possibly rank-deficient) finite-dimensional state $\omega$, set $\omega_\epsilon = (1 - \epsilon)\omega + \epsilon I / \dim(ABXY)$ for $0 < \epsilon < 1$. Choosing a rotation parameter $t_\epsilon$ for which the squared fidelity in Eq.~\eqref{eq:sm_fid_sup} lies within $\epsilon$ of its supremum yields a $2^\ell$-extendible state $\zeta_\epsilon$ on $AB$ obeying
\begin{equation}
F\qty((\omega_\epsilon)_{AB}, \zeta_\epsilon)^2 \ge 2^{-L_\ell(\omega_\epsilon)} - \epsilon.
\label{eq:sm_sing_eps}
\end{equation}
Because the set of $2^\ell$-extendible states on $AB$ is compact at fixed $\ell$, extracting a convergent subsequence $\zeta_{\epsilon_n} \to \zeta_{AB}$ as $\epsilon_n \downarrow 0$ and invoking continuity of fidelity and entropies proves Lemma~1 (Eq.~(14)).

\subsection{Shareability Bound, Noise Robustness, and Distillation}

For $k = 2^\ell \ge d - 1$, define
\begin{equation}
q_{d,\ell} = \frac{1 + (d - 1)/2^\ell}{2}.
\label{eq:sm_qdl}
\end{equation}
Every $k$-extendible state $\zeta_{AB}$ on $\mathbb{C}^d \otimes \mathbb{C}^d$ obeys
\begin{equation}
\Tr(P_- \zeta_{AB}) \le q_{d,\ell}.
\label{eq:sm_share_test}
\end{equation}
Indeed, averaging $U^{\otimes(k+1)}$ over the unitary group on a $k$-symmetric extension of $\zeta_{AB}$ preserves both $k$-extendibility and $\Tr(P_- \zeta_{AB})$ while projecting $\zeta_{AB}$ onto a Werner state~\cite{Werner1989}, for which Theorem~III.7 of Johnson and Viola~\cite{Johnson2013} gives $\Tr(\Fswap \zeta_{AB}) \ge -(d - 1)/k$, proving Eq.~\eqref{eq:sm_share_test} (equally when the extension acts on $A$).

For any state $\rho$ supported on $\operatorname{ran}(P_-)$, every purification of any extension $\omega$ obeys $(\Fswap \otimes I)\ket{\Psi} = -\ket{\Psi}$, so $(\Fswap \otimes I_{XY})\omega(\Fswap \otimes I_{XY}) = \omega$. Identifying the isomorphic spaces $A$ and $B$ therefore yields $\omega_{AXY} = \omega_{BXY}$ and $L_\ell = \ell c_\omega - (\ell - 2)s_\omega$. Because $\{P_-, I_{AB} - P_-\}$ accepts $\rho$ with probability $1$, monotonicity of fidelity gives $2^{-L_\ell} \le F(\rho, \zeta_{AB})^2 \le q_{d,\ell}$. For $\ell \ge 2$, using $s_\omega \ge \Esq(\rho)$ and taking the infimum over $c_\omega$ gives
\begin{equation}
\gamma(\rho) \ge \frac{-\log q_{d,\ell} - 2\Esq(\rho)}{\ell},
\label{eq:sm_support_tree}
\end{equation}
which proves Eq.~(15) of Theorem~3 for $\rho = \alpha_d$ via $\Esq(\alpha_d) \le U_d$ and $Q_{d,\ell} = -\log q_{d,\ell}$.

More generally, suppose $\rho$ has antisymmetric weight $p = \Tr(P_- \rho)$ satisfying $p \ge q_{d,\ell}$ with $\ell \ge 2$ and $2^\ell \ge d - 1$. Under $\{P_-, I_{AB} - P_-\}$, the classical root fidelity between $(p, 1 - p)$ and any $(p', 1 - p')$ with $p' \le q_{d,\ell} \le p$ is at most $\sqrt{p q_{d,\ell}} + \sqrt{(1 - p)(1 - q_{d,\ell})}$. Define
\begin{equation}
Q(p, q_{d,\ell}) = -2\log\qty(\sqrt{p q_{d,\ell}} + \sqrt{(1 - p)(1 - q_{d,\ell})}), \qquad
u = 2\sqrt{p(1 - p)}.
\label{eq:sm_noiseQ}
\end{equation}
Apply Lemma~1 twice on a fixed split extension $\omega$, once with reference $A$ (generating $2^\ell$ copies of $B$) and once with reference $B$ (generating $2^\ell$ copies of $A$). Both exponents are at least $Q(p, q_{d,\ell})$. Expanding the two swap-mismatch terms gives
\begin{align}
I(A:X|Y)_\omega - I(B:X|Y)_\omega &= \qty[S(A|Y)_\omega - S(B|Y)_\omega] - \qty[S(A|XY)_\omega - S(B|XY)_\omega], \nonumber \\
I(B:Y|X)_\omega - I(A:Y|X)_\omega &= \qty[S(B|X)_\omega - S(A|X)_\omega] + \qty[S(A|XY)_\omega - S(B|XY)_\omega].
\label{eq:sm_swap_cancel}
\end{align}
Summing both lines cancels $S(A|XY)_\omega - S(B|XY)_\omega$ identically, so the mean of the two exponents equals
\begin{equation}
\ell c_\omega - (\ell - 2)s_\omega + \frac{\ell}{4}\qty[S(A|Y) - S(B|Y) + S(B|X) - S(A|X)]_\omega.
\label{eq:sm_noise_mean}
\end{equation}
Write a purification of $\omega$ as $\sqrt{p}\ket{\Psi_-} + \sqrt{1 - p}\ket{\Psi_+}$ where $(\Fswap \otimes I)\ket{\Psi_\pm} = \pm\ket{\Psi_\pm}$. Its overlap with its swapped vector is $1 - 2p$, so the swapped state $\tilde{\omega} = (\Fswap \otimes I_{XY})\omega(\Fswap \otimes I_{XY})$ obeys $T(\omega, \tilde{\omega}) \le \sqrt{1 - (1 - 2p)^2} = u$. Because $\tilde{\omega}_{AY} = \omega_{BY}$ and $\tilde{\omega}_{AX} = \omega_{BX}$ under the identification $A \cong B$, trace-distance contractivity and Eq.~\eqref{eq:sm_fd} bound both conditional-entropy differences in Eq.~\eqref{eq:sm_noise_mean} by $f_d(u)$. Dividing by $\ell$ and using $s_\omega \ge \Esq(\rho)$ gives
\begin{equation}
\gamma(\rho) \ge \frac{Q(p, q_{d,\ell}) - 2\Esq(\rho)}{\ell} - \frac{1}{2}f_d(u)
\label{eq:sm_tree_noise}
\end{equation}
whenever $\ell \ge 2$, $2^\ell \ge d - 1$, and $p \ge q_{d,\ell}$. Let $P_+ = (I_{AB} + \Fswap)/2$ project onto the symmetric subspace, and define the normalized symmetric state $\beta_d = P_+ / \binom{d+1}{2}$ and the $d$-dimensional Werner family $W_p = p\alpha_d + (1 - p)\beta_d$ ($0 \le p \le 1$). For $p > 1/2$, writing $W_p = (2p - 1)\alpha_d + 2(1 - p)W_{1/2}$ and using separability of $W_{1/2}$ (the $U \otimes U$ average of an orthogonal product state) gives $\Esq(W_p) \le (2p - 1)U_d$. At $d = 64$, $\ell = 9$, and $p = 1 - 10^{-5}$, Eq.~\eqref{eq:sm_tree_noise} certifies $\gamma(W_p) > 0.016$ bits directly.

To complete Theorem~3 (Eq.~(16)), we verify distillability of $\alpha_d$ for every $d \ge 2$. For $1 \le i < j \le d$, set $\Pi_{ij} = \ketbra{i}{i} + \ketbra{j}{j}$. Because $\sum_{1 \le i < j \le d} \Pi_{ij} = (d - 1)I$, the operators $\Pi_{ij}/(d - 1)$ form a valid POVM on Alice's side. Alice applies their positive square roots and announces $(i, j)$, after which Bob projects onto $\Pi_{ij}$. Upon success, the post-measurement state lies in the one-dimensional antisymmetric subspace on $\operatorname{span}\{\ket{i}, \ket{j}\}$ and is a pure singlet. Each pair succeeds with probability $1/[(d - 1)\binom{d}{2}]$, so summing over all $\binom{d}{2}$ pairs yields
\begin{equation}
\frac{1}{d - 1} \le D(\alpha_d) \le \Esq(\alpha_d) \le U_d.
\label{eq:sm_anti_distill}
\end{equation}
For $\rho_d = \alpha_d^{\otimes m_d}$, independent processing and additivity give $D(\rho_d) = \Dcc(\rho_d) = \Theta(m_d/d) > 0$~\cite{Ganardi2024} at every finite $d$, while any integer sequence with $\log d \ll m_d \ll d$ drives $\Dcc(\rho_d) \le \Esq(\rho_d) \to 0$ and $\Ccc(\rho_d) \ge \Ecemi(\rho_d) \to \infty$~\cite{Lami2024}, proving Eq.~(16). Retaining $\Esq(\alpha_d) \ge 1/(d - 1)$ in $\ell\Ecemi(\alpha_d) \ge Q_{d,\ell} + (\ell - 2)\Esq(\alpha_d)$ also yields unconditional linear monogamy violations on the pure fully antisymmetric state $\ket{\Omega_d}$ at $d = 53$ ($\ell = 9$), where $52\Ecemi(\alpha_{53}) \ge [52\log(1024/564) + 7]/9 > 5.749 > \log 53$, and at $d = 64$ ($\ell = 9$), where $63\Ecemi(\alpha_{64}) > 6.605 > 6$.

\subsection{Exact Sharing Range, Monogamy Deficit, and Fixed-Dimension Bound}

We now complete all proofs behind Corollary~2 (Eq.~(17)) and Appendix~C (Eq.~(C2)). Fix an integer $r \ge 2$, arbitrary pairwise values $x_i = \Ecemi(A:B_i) \ge 0$ ($i = 1, \dots, r$), and write $t = \Ecemi(A:B_1\cdots B_r)$ and $x_{\max} = \max_i x_i$.

\textit{Hybrid lower bound, disentangling, and monogamy deficit.} Fix any index $i$ and place $B_i$ first. On any split extension with memory $X$ at $A$ and $Y$ at $B_1\cdots B_r$, the chain rule gives
\begin{align}
I(AX:B_1\cdots B_r Y) - I(X:Y)
&= I(AX:B_i Y) - I(X:Y) + \sum_{j \neq i} I(AX:B_j | Y B_{<j}) \nonumber \\
&\ge 2x_i + 2\sum_{j \neq i} \Esq(A:B_j),
\label{eq:sm_hybrid}
\end{align}
where $B_{<j}$ denotes all partners preceding $B_j$ in this ordering. The leading difference is twice the split cost of an extension of $AB_i$, while in each remaining term discarding $X$ from $AX$ and viewing $YB_{<j}$ as one joint memory contributes at least $2\Esq(A:B_j)$. Taking the infimum and dividing by $2$ yields
\begin{equation}
t \ge x_i + \sum_{j \neq i} \Esq(A:B_j).
\label{eq:sm_hybrid_final}
\end{equation}
Faithfulness of $\Esq$~\cite{Brandao2011,Brandao2012,Li2018} forces $t > x_{\max}$ whenever at least two $x_i$ are positive, verifying the disentangling condition~\cite{GourGuo2018}. Writing $s_j = \Esq(A:B_j)$ and $\gamma_j = x_j - s_j$, Eq.~\eqref{eq:sm_hybrid_final} becomes $t \ge \sum_{j=1}^r s_j + \gamma_i$. Maximizing over $i$ and subtracting from $\sum_{j=1}^r x_j = \sum_{j=1}^r (s_j + \gamma_j)$ proves the monogamy-deficit bound
\begin{equation}
\sum_{i=1}^r x_i - t \le \sum_{i=1}^r \gamma_i - \max_{1 \le i \le r} \gamma_i.
\label{eq:sm_deficit}
\end{equation}
At $r = 2$, this becomes $\Ecemi(A:B) + \Ecemi(A:C) - \Ecemi(A:BC) \le \min\{\gamma_{AB}, \gamma_{AC}\}$, so every violation of additive CEMI monogamy requires strict separation on at least two pairs.

\textit{Pure tripartite states.} For any pure tripartite state $\ket{\psi}_{ABC}$, purity implies $S(AB) = S(C)$ and $S(AC) = S(B)$, hence $I(A:B) + I(A:C) = 2S(A)$. Because $\Ecemi(A:BC) = S(A)$ while trivial memories give $\Ecemi(A:B) \le I(A:B)/2$ and $\Ecemi(A:C) \le I(A:C)/2$, every pure tripartite state satisfies $\Ecemi(A:B) + \Ecemi(A:C) \le \Ecemi(A:BC)$. Conversely, for any $x, y \ge 0$ and $t \ge x + y$, tensoring two bipartite pure states of entanglement entropies $x$ and $y$ (on $A_1 B_1$ and $A_2 C_1$) with a pure generalized Greenberger-Horne-Zeilinger state of entropy $t - x - y$ (on $A_3 B_2 C_2$) attains the exact pure-state interval $[x + y, \infty)$. Every three-party violation of additive CEMI monogamy therefore requires a mixed global state.

\textit{Attaining the entire interval with arbitrarily small collective squashed entanglement.} Fix $\epsilon > 0$ and relabel so that $x_1 \ge \cdots \ge x_r \ge x_{r+1} = 0$. If $x_1 = t = 0$, any product state suffices; if $x_1 = 0 < t$, apply only the randomized factor below with $s = t$. Assume now $x_1 > 0$. Refining the blocking construction of Lancien \textit{et al.}~\cite{Lancien2016}, take the unique pure fully antisymmetric state $\ket{\Omega_d}$ on $\bigwedge^d \mathbb{C}^d$ with
\begin{equation}
d = r^{2N} + 1,
\label{eq:sm_d_double}
\end{equation}
label one particle $A$, let $B_{\mathrm{all}}$ denote the remaining $d - 1 = r^{2N}$ particles, and let $e_j$ be the CEMI between $A$ and any $r^j$ particles in $B_{\mathrm{all}}$ for $0 \le j \le N$. For large $N$, Theorem~3 gives $e_0 = \Ecemi(\alpha_d) \ge c/\log d$ for a fixed constant $c > 0$ (such as $c = 1/2$), while monotonicity and purity give $e_0 \le e_1 \le \cdots \le e_N \le \log d$. Multiplying the $N$ consecutive ratios shows that some $j < N$ obeys
\begin{equation}
1 \le \frac{e_{j+1}}{e_j} \le \qty(\frac{e_N}{e_0})^{1/N} \le \qty(\frac{(\log d)^2}{c})^{1/N} = 1 + o(1).
\label{eq:sm_block_ratio}
\end{equation}
Retain $r$ disjoint blocks of $r^j$ particles as $B_1, \dots, B_r$ (discarding the rest except $A$). Each block has CEMI $e_j$ with $A$, while all $r$ blocks together contain $r^{j+1} \le r^N$ particles and have collective CEMI $e_{j+1}$. Because at least $r^{2N - j - 1} \ge r^N$ disjoint collections of size $r^{j+1}$ fit inside $B_{\mathrm{all}}$, permutation symmetry and monogamy of $\Esq$~\cite{Koashi2004} bound the block squashed entanglement $s_{\mathrm{block}} = \Esq(A:B_1\cdots B_r)$ by
\begin{equation}
r^N s_{\mathrm{block}} \le \Esq(A:B_{\mathrm{all}}) = \log d \implies s_{\mathrm{block}} \le \frac{\log d}{r^N}.
\label{eq:sm_sblock}
\end{equation}

Choose an integer $n \ge 1$ with $ne_j \ge x_1$ and form a mixture over $r + 1$ branches recorded in identical locally readable orthogonal flags at every party. For $1 \le i \le r$, branch $i$ occurs with probability $p_i = (x_i - x_{i+1})/(ne_j)$ and holds $n$ copies of the grouped state with partners $1, \dots, i$ retained and partners $i + 1, \dots, r$ replaced by pure local states. Branch $r + 1$ occurs with probability $1 - x_1/(ne_j)$ and is product. Across every cut separating $A$ from a subset of partners, convexity gives an upper bound equal to the weighted average of the branch CEMI values, while locally reading the flag gives the matching lower bound by average LOCC monotonicity~\cite{Yang2008}. By additivity, partner $h$ receives $ne_j$ on branches $i \ge h$ and $0$ otherwise, so $\Ecemi(A:B_h) = \sum_{i=h}^r (x_i - x_{i+1}) = x_h$ exactly. The collective CEMI $t_0$ obeys
\begin{equation}
x_1 \le t_0 \le \frac{x_1}{ne_j}\,(ne_{j+1}) = x_1\frac{e_{j+1}}{e_j} = x_1[1 + o(1)],
\label{eq:sm_flags}
\end{equation}
with $t_0 = x_1$ identically when at most one $x_i > 0$. Meanwhile, convexity, monotonicity under discarding partners, and additivity of $\Esq$ cancel $n$ and give
\begin{equation}
\Esq^{(0)} \le \sum_{i=1}^r p_i\, n s_{\mathrm{block}} = \frac{x_1}{e_j} s_{\mathrm{block}} \le \frac{x_1}{c}\frac{(\log d)^2}{r^N} \xrightarrow{N\to\infty} 0.
\label{eq:sm_esq_vanish}
\end{equation}
Pick $N$ large enough that $\Esq^{(0)} < \epsilon/2$ and (whenever $t > x_1$) $t_0 < t$.

If $s = t - t_0 = 0$, the proof is complete. If $s > 0$, use Theorem~3 to pick $d'$ obeying $\Esq(\alpha_{d'})/\Ecemi(\alpha_{d'}) < \epsilon/(2s)$, choose an integer $m \ge 1$ with $m\Ecemi(\alpha_{d'}) \ge s$, and mix $\alpha_{d'}^{\otimes m}$ (weight $w = s/[m\Ecemi(\alpha_{d'})]$) with a product state (weight $1 - w$) using a locally readable binary flag to obtain a bipartite state $\theta_{AC}$ obeying $\Ecemi(A:C)_\theta = s$ and $\Esq(A:C)_\theta = s\,\Esq(\alpha_{d'})/\Ecemi(\alpha_{d'}) < \epsilon/2$. Let $L = \dim C$ and choose a complete Weyl unitary basis $\{U_\nu\}_{\nu=1}^{L^2}$ satisfying $L^{-2}\sum_\nu U_\nu H U_\nu^\dagger = (\Tr H/L)I_L$~\cite{Werner2001}. Apply the encoding channel
\begin{equation}
\mathcal{N}(H) = \frac{1}{L^2}\sum_{\nu=1}^{L^2} U_\nu H U_\nu^\dagger \otimes \ketbra{\nu}{\nu}
\label{eq:sm_weyl}
\end{equation}
to $C$, giving the first output to $B_1$, the key $\nu$ to $B_2$, and pure local states to $B_3, \dots, B_r$. Tracing out $B_2$ leaves $\theta_A \otimes (I_L/L)$ and tracing out $B_1$ leaves $\theta_A \otimes (I_{L^2}/L^2)$, so every pairwise CEMI vanishes. Jointly, $B_1 B_2$ can read $\nu$ and apply $U_\nu^\dagger$ to recover $C$ reversibly, so local monotonicity in both directions preserves $\Ecemi(A:B_1\cdots B_r) = s$ and $\Esq(A:B_1\cdots B_r) < \epsilon/2$. Tensoring with the flagged grouping state preserves every $x_i$, achieves collective CEMI $t_0 + s = t$, and obeys $\Esq(A:B_1\cdots B_r) < \epsilon$ by additivity, proving Corollary~2.

\textit{Fixed-dimension quantitative monogamy bound.} Suppose the central dimension $D = \dim A \ge 2$ is fixed while all partner dimensions remain unrestricted. On $[0, 1 - 1/D]$, define
\begin{equation}
h_D(u) = h(u) + u\log(D - 1).
\label{eq:sm_hD}
\end{equation}
Direct differentiation gives $h_D'(u) = \log[(D - 1)(1 - u)/u] > 0$ and $h_D''(u) = -[u(1 - u)\ln 2]^{-1} < 0$ on $(0, 1 - 1/D)$, so $h_D$ is strictly increasing and strictly concave with range $[0, \log D]$. Any pure bipartite state $\ket{\psi}_{AB}$ with largest squared Schmidt coefficient $\lambda_{\max}$ has $u(\psi) = 1 - \lambda_{\max} \in [0, 1 - 1/D]$ and entanglement entropy $S(\psi_A) \le h_D(u(\psi))$. By the convex-roof equivalence of Streltsov, Kampermann, and Bru\ss~\cite{Streltsov2010}, the geometric measure $u(\rho) = 1 - \max_{\sigma \in \mathrm{SEP}} F(\rho, \sigma)^2$ equals the convex roof of $u(\psi)$. Taking a minimizing pure ensemble and applying concavity of $h_D$ gives $\Ecemi(\rho) \le E_F(\rho) \le h_D(u(\rho)) \le \log D$, hence $u(\rho) \ge h_D^{-1}(\Ecemi(\rho))$. Meanwhile, $1 - F^2 \le 2(1 - F) \le \norm{\rho - \sigma}_1$~\cite{Fuchs1999} gives $u(\rho) \le \inf_{\sigma \in \mathrm{SEP}} \norm{\rho - \sigma}_1$. Combining one-way LOCC faithfulness $\Esq(\rho) \ge c_{\mathrm{LOCC}} \inf_{\sigma \in \mathrm{SEP}} \norm{\rho - \sigma}_{\mathrm{LOCC}_1}^2$ ($c_{\mathrm{LOCC}} > 0$ universal)~\cite{Brandao2011,Brandao2012,LiWinter2014} with local-to-global distinguishability $\norm{\Delta}_{\mathrm{LOCC}_1} \ge c_{\mathrm{dist}} D^{-1} \norm{\Delta}_1$ for traceless Hermitian $\Delta$ ($c_{\mathrm{dist}} > 0$ universal, independent of $\dim B$)~\cite{Correa2022} yields
\begin{equation}
\Esq(\rho) \ge \frac{c_0}{D^2}\qty[h_D^{-1}(\Ecemi(\rho))]^2, \qquad c_0 = c_{\mathrm{LOCC}}\, c_{\mathrm{dist}}^2 > 0.
\label{eq:sm_esq_fixedD}
\end{equation}
Substituting Eq.~\eqref{eq:sm_esq_fixedD} into Eq.~\eqref{eq:sm_hybrid_final} and maximizing over $i$ proves Eq.~(C2),
\begin{equation}
t \ge \max_i \qty[x_i + \frac{c_0}{D^2}\sum_{j \neq i} \qty[h_D^{-1}(x_j)]^2].
\label{eq:sm_mono_fixedD}
\end{equation}

\section{Quantitative Bounds for Dephased Bell and Werner States}
\label{sec:sm_examples}

This section derives the explicit quantitative certificates referenced in Corollary~1 and Appendix~B. We first obtain the closed-form classical squashed entanglement for every two-qubit state supported on $\operatorname{span}\{\ket{00}, \ket{11}\}$. Next we construct an entangled two-qubit environment and combine a tightened binary Holevo inequality with a sharpened binary angular continuity bound to certify $\gamma(\rho_q) > 1/50{,}000$ bits across $0.85 \le q \le 0.88$. Finally, we derive the classical-quantum gap lower bound for noisy high-dimensional Werner states and contrast it with the weak-noise direct bound of Sec.~\ref{sec:sm_tree}.

\subsection{Exact Classical Cost for Maximally Correlated Qubits}

Any state supported on $\operatorname{span}\{\ket{00}, \ket{11}\}$ can be rotated by local phase gates into the real logical-qubit form
\begin{equation}
\rho(x,z) = \frac{1}{2}\begin{pmatrix} 1 + z & x \\ x & 1 - z \end{pmatrix},
\qquad x \ge 0, \quad x^2 + z^2 \le 1,
\label{eq:sm_logical}
\end{equation}
where $x$ is twice the coherence magnitude, $z$ is the population imbalance, and $\rho_q = \rho(q, 0)$ is the partially dephased Bell pair. Writing $H_{\mathrm{b}}(u) = h((1 + u)/2)$, the marginals have eigenvalues $(1 \pm z)/2$ while $\rho(x,z)$ has eigenvalues $(1 \pm \sqrt{x^2 + z^2})/2$, so half the mutual information is
\begin{equation}
m(x,z) = H_{\mathrm{b}}(z) - \frac{1}{2}H_{\mathrm{b}}\qty(\sqrt{x^2 + z^2}).
\label{eq:sm_m_xz}
\end{equation}
On $(0, 1)$, define the analytic series function
\begin{equation}
\varphi(u) = \frac{\operatorname{atanh}(\sqrt{u})}{\sqrt{u}} = \sum_{j=0}^\infty \frac{u^j}{2j + 1},
\label{eq:sm_phi_def}
\end{equation}
with $\varphi(0) = 1$, and let $x_c \approx 0.957504$ be the unique solution of $\varphi(x_c^2) = 2$. Set $z_*(0) = 1$, define $z_*(x) \in (0, \sqrt{1 - x^2})$ for $0 < x < x_c$ as the unique solution of
\begin{equation}
\varphi(x^2 + z_*^2) = 2\varphi(z_*^2),
\label{eq:sm_zstar}
\end{equation}
and set $z_*(x) = 0$ for $x_c \le x \le 1$. We prove that
\begin{equation}
\Esqcl\qty(\rho(x,z)) = M(x,z) = m\qty(x, \max\{\abs{z}, z_*(x)\}).
\label{eq:sm_exact_roof}
\end{equation}

Put $a = z^2$ and $b = x^2 + z^2$. Direct differentiation gives $\varphi'(u) = [(1 - u)^{-1} - \varphi(u)]/(2u) > 0$. Setting $\kappa(u) = \varphi(u)/\varphi'(u) + 2u$ and using $\varphi(u) + 2u\varphi'(u) = (1 - u)^{-1}$ yields
\begin{equation}
\frac{1}{\kappa(u)} = (1 - u)\varphi'(u) = \frac{1 - (1 - u)\varphi(u)}{2u} = \sum_{n=0}^{\infty} \frac{u^n}{(2n + 1)(2n + 3)}.
\label{eq:sm_invK}
\end{equation}
Because every series coefficient is positive, $1/\kappa(u)$ is strictly increasing and $\kappa(u)$ is strictly decreasing on $[0, 1)$. In particular, $\kappa'(u) = 3 - \varphi\varphi''/(\varphi')^2 < 0$ implies $\varphi\varphi'' > 3(\varphi')^2 > (\varphi')^2$, so $\varphi$ is strictly log-convex and rises from $1$ to $+\infty$.

Using $H_{\mathrm{b}}'(r) = -r\varphi(r^2)/\ln 2$ on $(-1, 1)$, the first partial derivatives of Eq.~\eqref{eq:sm_m_xz} on $x^2 + z^2 < 1$ are
\begin{equation}
2(\ln 2)\,m_x = x\varphi(b), \qquad
2(\ln 2)\,m_z = z\qty[\varphi(b) - 2\varphi(a)].
\label{eq:sm_m_derivs}
\end{equation}
At fixed $x > 0$, strict log-convexity implies that $\varphi(a + x^2)/\varphi(a)$ increases strictly with $a$ from $\varphi(x^2)$ to $+\infty$ as $a \uparrow 1 - x^2$. For $0 < x < x_c$, this ratio crosses $2$ uniquely, proving existence, uniqueness, and smoothness of $z_*(x)$, with $m_z < 0$ for $0 < z < z_*(x)$ and $m_z > 0$ for $z > z_*(x)$. For $x \ge x_c$, $m_z > 0$ for all $z > 0$, so $z_*(x) = 0$.

Abbreviate $\phi_a = \varphi(a)$, $\phi_b = \varphi(b)$, $\phi_a' = \varphi'(a)$, and $\phi_b' = \varphi'(b)$. On the outer region $\abs{z} \ge z_*(x)$ (where $\phi_b \ge 2\phi_a$), the Hessian of $2(\ln 2)\,m$ is
\begin{equation}
\begin{pmatrix}
\phi_b + 2x^2 \phi_b' & 2xz \phi_b' \\
2xz \phi_b' & \phi_b - 2\phi_a + 2z^2(\phi_b' - 2\phi_a')
\end{pmatrix}.
\label{eq:sm_hess}
\end{equation}
Since $\kappa(a) > \kappa(b)$ gives $\phi_a/\phi_a' - \phi_b/\phi_b' > 2x^2$ and $\phi_b \ge 2\phi_a$, we obtain $\phi_b(\phi_b' - 2\phi_a') - 4x^2\phi_a'\phi_b' > 0$. The determinant of Eq.~\eqref{eq:sm_hess} is
\begin{equation}
(\phi_b + 2x^2 \phi_b')(\phi_b - 2\phi_a) + 2z^2\qty[\phi_b(\phi_b' - 2\phi_a') - 4x^2 \phi_a' \phi_b'] \ge 0,
\label{eq:sm_hess_det}
\end{equation}
proving convexity of $m$ on the outer region. On the open central region $0 < x < x_c$, $\abs{z} < z_*(x)$, the curve $z = z_*(x) > 0$ obeys $m_z(x, z_*(x)) = 0$ with $m_{zz} > 0$, so implicit differentiation gives $z_*'(x) = -m_{xz}/m_{zz}$. Hence $M(x, z) = g(x) = m(x, z_*(x))$ satisfies $g'(x) = m_x \ge 0$ and $g''(x) = m_{xx} + m_{xz}z_*' = m_{xx} - m_{xz}^2/m_{zz} > 0$ by Eq.~\eqref{eq:sm_hess_det}. Across the interface $z = \pm z_*(x)$ (including the transition point $(x_c, 0)$, where $z_*(x_c) = 0$ and $m_z = 0$), the gradients and one-sided derivatives match continuously. Along any closed interior segment in $x > 0$, the real-analytic switching function $\varphi(x^2 + z^2) - 2\varphi(z^2)$ either vanishes identically or has finitely many zeros, so the directional derivative is continuous and nondecreasing across the segment. Continuity extends $M$ to the closed half-disk, and monotonicity in $x$ plus the triangle inequality extend convexity of $M(\norm{\mathbf{x}}, z)$ to all complex coherences $\mathbf{x}$. Since $M \le m$, Jensen's inequality gives $\Esqcl(\rho(x,z)) \ge M(x,z)$. Mixing $\rho(x, z_*)$ and $\rho(x, -z_*)$ with weights $(1 \pm z/z_*)/2$ attains $M(x,z)$ for $\abs{z} < z_*(x)$, while the trivial ensemble attains it for $\abs{z} \ge z_*(x)$, proving Eq.~\eqref{eq:sm_exact_roof}.

\subsection{Certified Separation Interval for Dephased Bell Pairs}

In the dephasing family $\rho_q = \rho(q, 0)$, we prove that every $q \in [0.85, 0.88]$ satisfies
\begin{equation}
G(\rho_q) > 0.0228, \qquad
\gamma(\rho_q) > \frac{1}{50{,}000} \text{ bits}.
\label{eq:sm_twoq_cert}
\end{equation}

\textit{Classical tangent and quantum chord.} By convexity of $g(q) = M(q, 0)$, its tangent at $q_0 = 0.866$ lower bounds $\Esqcl(\rho_q)$ everywhere. Using the rational logarithm enclosure
\begin{equation}
0 \le \ln x - 2\sum_{j=0}^{23} \frac{y^{2j+1}}{2j + 1} \le \frac{2y^{49}}{49(1 - y^2)}, \qquad
y = \frac{x - 1}{x + 1} \quad (1 \le x \le 2),
\label{eq:sm_log_enc}
\end{equation}
together with range reduction $x = 2^k \tilde{x}$ ($k \in \mathbb{Z}$, $1 \le \tilde{x} < 2$, $\ln x = k\ln 2 + \ln\tilde{x}$) for arguments outside $[1, 2]$, and summing $\varphi(u)$ through $j = 239$ with tail bound $u^{240}/[481(1 - u)]$, certifies opposite signs in Eq.~\eqref{eq:sm_zstar} at $0.43483$ and $0.43484$. This establishes
\begin{equation}
0.43483 < z_*(q_0) < 0.43484, \qquad
g(q_0) > 0.80130, \qquad
1.338 < g'(q_0) = \frac{q_0 \varphi(q_0^2 + z_*^2)}{2\ln 2} < 1.339.
\label{eq:sm_decimal}
\end{equation}
For the quantum upper bound, split the purifying environment into two qubits $E$ and $E'$~\cite{Takeoka2014,Arqand2023} that remain entangled at fixed logical label. Put $\ket{v_\pm} = \sum_{i,j} (V_\pm)_{ij}\ket{ij}_{EE'}$ with
\begin{equation}
V_\pm = \begin{pmatrix} a & \pm b \\ \pm b & c \end{pmatrix}, \qquad
c = 0.074, \quad
b = \sqrt{\frac{1 - q}{4}}, \quad
a = \sqrt{\frac{1 + q}{2} - c^2},
\label{eq:sm_Vpm}
\end{equation}
so $\braket{v_\pm}{v_\pm} = a^2 + 2b^2 + c^2 = 1$ and $\braket{v_+}{v_-} = a^2 - 2b^2 + c^2 = q$. Retain $E$ in the purification $\ket{\Psi} = (\ket{00}\ket{v_+} + \ket{11}\ket{v_-})/\sqrt{2}$. Each fixed-label reduced state on $E$ is $\tau_\pm = V_\pm V_\pm^\dagger$, with unit trace, determinant $(\det V_\pm)^2 = (ac - b^2)^2$, and smaller eigenvalue $v = [1 - \sqrt{1 - 4(ac - b^2)^2}]/2$. The average marginal $\omega_E = (\tau_+ + \tau_-)/2 = \operatorname{diag}(a^2 + b^2, b^2 + c^2)$ equals $\omega_{E'}$ by symmetry of $V_\pm$, so $S(ABE) = S(E') = S(E) = h(b^2 + c^2)$. Meanwhile $\omega_{AE} = \frac{1}{2}(\ketbra{0}{0}_A \otimes \tau_+ + \ketbra{1}{1}_A \otimes \tau_-)$ is block diagonal, giving $S(AE) = S(BE) = 1 + h(v)$ and
\begin{equation}
\Esq(\rho_q) \le U(q) = 1 + h(v) - h(b^2 + c^2), \qquad
U(0.85) < 0.75684, \qquad U(0.88) < 0.79721,
\label{eq:sm_bell_trial}
\end{equation}
verified by bracketing square roots to $10^{-12}$ and applying Eq.~\eqref{eq:sm_log_enc}. Convexity of $\Esq$ along the affine family $\rho_q$ places $\Esq(\rho_q)$ below the chord joining these two values. Subtracting this chord from the tangent at $q_0$ gives an affine lower bound exceeding $0.80130 - 0.016(1.339) - 0.75684 = 0.023036$ at $q = 0.85$ and $0.80130 + 0.014(1.338) - 0.79721 = 0.022822$ at $q = 0.88$, proving $G(\rho_q) > 0.0228$ across $[0.85, 0.88]$.

\textit{Converting $G$ into $\gamma$.} Because $\supp\rho_q \subseteq \operatorname{span}\{\ket{00}, \ket{11}\}$, any purification of any split extension $\omega_{ABXY}$ takes the form $\ket{00}_{AB}\ket{\phi_0}_{XYR} + \ket{11}_{AB}\ket{\phi_1}_{XYR}$. Tracing out $B$ and $R$ removes cross terms via $\braket{0}{1}_B = 0$, leaving $\omega_{AXY}$ (and symmetrically $\omega_{BXY}$) strictly binary classical on the physical reference. For any binary ensemble $\mathcal{E} = \{(p, \sigma_0), (1 - p, \sigma_1)\}$ with $0 < p < 1$, root fidelity $F = F(\sigma_0, \sigma_1)$, Holevo information $\chi$, and accessible information $I_{\mathrm{acc}}$, the fidelity-preserving measurement bound~\cite{FuchsCaves1995,JainNayak2007} states
\begin{equation}
I_{\mathrm{acc}} \ge -\log\qty[1 - 2p(1 - p)(1 - F)],
\label{eq:sm_jn}
\end{equation}
while for $p \in \{0, 1\}$ both $\chi$ and $I_{\mathrm{acc}}$ vanish. Setting $b_0 = 2p(1 - p)(1 - F) \in [0, 1/2]$ yields $b_0 \le 1 - 2^{-I_{\mathrm{acc}}} \le (\ln 2)I_{\mathrm{acc}}$. By Uhlmann's theorem~\cite{Uhlmann1976}, purifications of $\sigma_0, \sigma_1$ with overlap $F$ have average-state smaller eigenvalue $r = (1 - \sqrt{1 - 4D_0})/2$ where $D_0 = p(1 - p)(1 - F^2)$. Direct algebra gives
\begin{equation}
r(1 - r) = D_0 = b_0 - \frac{b_0^2}{4p(1 - p)} \le b_0(1 - b_0),
\label{eq:sm_rb}
\end{equation}
so $r \le b_0 \le (\ln 2)I_{\mathrm{acc}}$. Since purification cannot decrease Holevo information,
\begin{equation}
\chi \le \Phi(I_{\mathrm{acc}}), \qquad
\Phi(t) = h\qty(\min\qty{\tfrac{1}{2},\, (\ln 2)\,t}),
\label{eq:sm_chi_Phi}
\end{equation}
where $\Phi$ is nondecreasing and concave.

Next we tighten the binary angular continuity constant. For a joint distribution $P(r, z)$ with binary $r$, set $v_{rz} = \sqrt{P(r, z)}$ and $\mathcal{L} = -\ln P(R|Z)$. As in Sec.~\ref{sec:sm_extract}, $\partial H_e / \partial v_{rz} = -2v_{rz}\ln P(r|z)$ and $v \cdot \nabla H_e = 2H_e(R|Z)$, so the spherical tangential gradient obeys
\begin{equation}
\norm{\nabla_{\mathrm{tan}} H_e(R|Z)}_2^2 = \norm{\nabla H_e}_2^2 - (v \cdot \nabla H_e)^2 = 4\operatorname{Var}(\mathcal{L}).
\label{eq:sm_grad_var}
\end{equation}
Let $t_0 > 0$ solve $t_0 \tanh t_0 = 1$, set $p_0 = (1 + e^{2t_0})^{-1}$, and put $a = \ln(2\cosh t_0) - 1$. Differentiating $M_a(p)$ on $(0, 1)$ gives
\begin{align}
M_a(p) &= p(\ln p + a)^2 + (1 - p)\qty[\ln(1 - p) + a]^2, \nonumber \\
M_a'(p) &= \ln\frac{p}{1 - p}\qty[\ln\qty(p(1 - p)) + 2 + 2a].
\label{eq:sm_Ma_deriv}
\end{align}
Because $p_0(1 - p_0) = (4\cosh^2 t_0)^{-1}$, the bracket vanishes uniquely at $p = p_0$ on $(0, 1/2)$, making $p_0$ and $1 - p_0$ the global maximizers on $[0, 1]$. Evaluating $\ln p_0 + a = -(t_0 + 1)$ and $\ln(1 - p_0) + a = t_0 - 1$ gives $M_a(p_0) = t_0^2 + 1 - 2t_0\tanh t_0 = t_0^2 - 1$. Because $e^{12} > \sum_{k=0}^{29} 12^k/k! > 161{,}051 = 11^5$, we have $e^{12/5} > 11$, which is equivalent to $(6/5)\tanh(6/5) > 1$ and hence $t_0 < 6/5$. Therefore,
\begin{equation}
\operatorname{Var}(\mathcal{L}) \le \mathbb{E}\qty[(\mathcal{L} - a)^2] \le t_0^2 - 1 < \frac{11}{25}.
\label{eq:sm_var_bound}
\end{equation}
Integrating along the shortest spherical arc and converting to bits yields
\begin{equation}
\abs{S(R|Z)_P - S(R|Z)_Q} \le \frac{2\sqrt{11}}{5\ln 2}\arccos F(P, Q).
\label{eq:sm_bin_ang}
\end{equation}

Select the side with smaller excess $\delta = \min(\delta_X, \delta_Y) \le c_\omega - s_\omega$ (swapping $(A, X)$ with $(B, Y)$ when $\delta_Y < \delta_X$). Applying Eq.~\eqref{eq:sm_bin_ang} with Eq.~\eqref{eq:sm_rec_fid} bounds $\lambda \le [2\sqrt{11}/(5\ln 2)]\sqrt{\delta\ln 2}$. Measuring $Y$ optimally in each branch $z$ yields $\sum_z p_z I_{\mathrm{acc}}^z \le \lambda$, and Eq.~\eqref{eq:sm_chi_Phi} with concavity gives $I(R:Y|Z) \le \Phi(\lambda)$. Substituting into Eq.~\eqref{eq:sm_record} and taking the infimum over split extensions gives
\begin{equation}
G(\rho_q) \le \gamma(\rho_q) + \frac{1}{2}h\qty(\min\qty{\frac{1}{2},\, \frac{2\sqrt{11}}{5}\sqrt{\gamma(\rho_q)\ln 2}}).
\label{eq:sm_bin_G}
\end{equation}
If $\gamma(\rho_q) \le 1/50{,}000$, then $(44/25)(\ln 2)/50{,}000 < 0.00494^2$ and Eq.~\eqref{eq:sm_log_enc} yields $1/50{,}000 + h(0.00494)/2 < 0.02251$, contradicting $G(\rho_q) > 0.0228$ and proving Eq.~\eqref{eq:sm_twoq_cert}. Under an independently validated real-coherence dephasing model, measuring $\sigma_x \otimes \sigma_x$ on $n$ copies gives a Hoeffding confidence radius $\sqrt{2\ln(2/\alpha)/n}$ at coverage $1 - \alpha$~\cite{Hoeffding1963} (dropping below $0.015$ for $n = 32{,}791$ at $\alpha = 0.05$), whereas verifying membership in the dephasing family itself requires separate checks beyond a single correlator.

\subsection{Noisy High-Dimensional Werner States}

Consider again the $d$-dimensional Werner family $W_p = p\alpha_d + (1 - p)\beta_d$ ($0 \le p \le 1$), where $\beta_d = P_+ / \binom{d+1}{2}$. Write the binary relative entropy as
\begin{equation}
D_{\mathrm{bin}}(p \Vert q) = p\log\frac{p}{q} + (1 - p)\log\frac{1 - p}{1 - q}.
\label{eq:sm_dbin}
\end{equation}
For any state $\sigma$ on $\mathbb{C}^d \otimes \mathbb{C}^d$, set $p_\sigma = \Tr(P_- \sigma)$. On its marginal product, the swap identity and $\Tr(\sigma_A \sigma_B) \ge 0$ yield
\begin{equation}
q_\sigma = \Tr\qty[P_-(\sigma_A \otimes \sigma_B)] = \frac{1 - \Tr(\sigma_A \sigma_B)}{2} \le \frac{1}{2}.
\label{eq:sm_qsig}
\end{equation}
Monotonicity of relative entropy under $\{P_-, I_{AB} - P_-\}$ gives $I(A:B)_\sigma \ge D_{\mathrm{bin}}(p_\sigma \Vert q_\sigma)$. When $p_\sigma \ge 1/2$, direct differentiation gives $\partial_q D_{\mathrm{bin}}(p_\sigma \Vert q) = (q - p_\sigma)/[q(1 - q)\ln 2] \le 0$ for $q \le p_\sigma$, so raising $q_\sigma$ to $1/2$ yields
\begin{equation}
D_{\mathrm{bin}}(p_\sigma \Vert q_\sigma) \ge D_{\mathrm{bin}}(p_\sigma \Vert 1/2) = 1 - h(p_\sigma).
\label{eq:sm_dbin_half}
\end{equation}
Defining the piecewise convex function
\begin{equation}
b(p) = \begin{cases}
0, & 0 \le p \le \frac{1}{2}, \\
\frac{1}{2}\qty[1 - h(p)], & \frac{1}{2} < p \le 1,
\end{cases}
\label{eq:sm_bp}
\end{equation}
we have $m(\sigma) \ge b(p_\sigma)$ for every state $\sigma$, so Jensen's inequality gives $\Esqcl(\rho) \ge b(\Tr(P_- \rho))$. Combining this with $\Esq(W_p) \le (2p - 1)U_d$ for $p > 1/2$ proves
\begin{equation}
G(W_p) \ge \frac{1 - h(p)}{2} - (2p - 1)U_d.
\label{eq:sm_werner_G}
\end{equation}
At $d = 64$ and $p = 3/4$, Eq.~\eqref{eq:sm_werner_G} certifies $G(W_{3/4}) > 0.07216$ bits, which proves strict CEMI separation via Theorem~1 across a broad noise regime, whereas the direct bit-valued lower bound on $\gamma(W_p)$ at weak noise is given by Eq.~\eqref{eq:sm_tree_noise}.

\bibliography{Refs}